# DeepGrasp: An All-in-One Deep Learning Reconstruction Framework for Highly Accelerated Time-Resolved 4D Radial MRI

Haoyang Pei[1,2,3], Jingjia Chen[1,2], Sungmin Woo[1], Alberto Vargas[1], Yao Wang[3], Hersh Chandarana[1,2], Li Feng[1,2]

1. Bernard and Irene Schwartz Center for Biomedical Imaging, Department of Radiology, New York University Grossman School of Medicine, New York, NY, USA.

2. Center for Advanced Imaging Innovation and Research ($CAI^2R$), Department of Radiology, New York University Grossman School of Medicine, New York, NY, USA.

3. Department of Electrical and Computer Engineering, NYU Tandon School of Engineering, New York, NY, USA

**Word Count:** 5360

**Running Header:** All-in-One DeepGrasp MRI

**Grant Support:** NIH R01EB030549 and P41EB017183

Address correspondence to:

Li Feng, PhD
Center for Advanced Imaging Innovation and Research ($CAI^2R$)
New York University Grossman School of Medicine
660 First Avenue
New York, NY, USA 10016
Email: Li.Feng@nyulangone.org

# Abstract

**Purpose:** To develop DeepGrasp, an all-in-one framework for highly accelerated time-resolved 4D GRASP MRI reconstruction across different applications without application-specific retraining or fine-tuning.

**Methods:** DeepGrasp jointly trained a self-supervised deep subspace network across different MRI applications for image reconstruction. For acquisitions with navigators, a temporal basis was estimated directly from navigator data for low-rank subspace reconstruction. For acquisitions without navigators, a separate low-resolution network was jointly trained using a multi-step strategy for temporal basis estimation from low-spatial-resolution radial k-space. A temporal frame-adaptive training strategy was developed for both networks to accommodate different acquisition durations and numbers of temporal frames. A total of 331 3D GRASP datasets from 8 MRI applications were used for model development and evaluation, including 3 applications not included in training for evaluating generalization.

**Results:** DeepGrasp reconstructed time-resolved 4D images from 2-3 imaging spokes per frame at temporal resolutions of 0.37-1.5 s per 3D volume. Compared to GRASP-Pro at the same temporal resolution, DeepGrasp achieved higher reader scores for overall image quality (4.31 vs 3.35, $P < 0.001$) and substantially reduced reconstruction time by ~41-77-fold. The joint model achieved comparable performance to application-specific models and was successfully applied to three applications unseen during training. Temporal frame-adaptive training improved robustness to different acquisition durations, while the proposed multi-step training strategy improved temporal basis estimation in acquisitions without navigators.

**Conclusion:** DeepGrasp enabled high-quality and efficient time-resolved 4D GRASP MRI reconstruction across different applications using a single trained framework, with the potential to improve GRASP MRI performance in clinical practice.

# 1. Introduction

Golden-angle RAdial Sparse Parallel (GRASP) MRI enables dynamic volumetric MRI with flexible temporal resolution by combining continuous golden-angle radial acquisition (e.g., 3D stack-of-stars sampling) with multicoil compressed sensing reconstruction[1–5]. Conventional GRASP reconstruction typically requires tens of spokes per frame for adequate image quality. The resulting long temporal footprint limits temporal resolution and causes intraframe motion blurring, particularly in free-breathing abdominal MRI[6,7]. GRASP-Pro addresses this limitation through low-rank subspace reconstruction, enabling sub-second time-resolved 4D MRI with only 2-3 spokes per frame[8]. Such high temporal resolution shortens the temporal footprint of each frame[9], and our earlier work showed that this effectively reduces intraframe motion blurring without explicit motion compensation while preserving image quality[10,11].

GRASP-Pro reconstruction requires a temporal basis for the subspace constraint, which was originally estimated from low-spatial-resolution radial k-space using an intermediate GRASP reconstruction step[8]. At such high temporal resolutions, however, conventional GRASP may not reliably reconstruct low-spatial-resolution dynamic images from only 2-3 spokes per frame, which can compromise temporal basis estimation. To address this problem, a navi-stack-of-stars acquisition scheme was developed, in which a 2D navigator is periodically acquired in golden-angle stack-of-stars acquisition[11–13]. These navigators provide high-temporal-resolution information about both contrast dynamics and respiratory motion, allowing reliable estimation of a temporal basis without intermediate reconstruction. While this development has enabled more robust sub-second time-resolved 4D MRI, many clinical GRASP acquisitions, especially those outside the abdomen, still do not use navigators and require an alternative approach for reliable temporal basis estimation.

Reconstruction time is another challenge for highly accelerated 4D GRASP MRI. GRASP-Pro uses iterative optimization that becomes time-consuming for hundreds of temporal frames. Deep learning can reduce reconstruction times[14–16]. Prior radial MRI studies have used supervised deep learning with iterative reconstructions as references[17,18]. However, conventional spatiotemporal networks for long image series require substantial GPU memory[19,20]. Deep subspace reconstruction addresses this issue by reconstructing a small number of spatial coefficient images within a low-dimensional temporal subspace rather than hundreds of image frames[21–25]. Existing deep subspace methods, however, mainly rely on either predefined dictionaries or separately acquired navigators for temporal basis estimation, and reliable basis estimation directly from highly undersampled imaging data without navigators remains challenging. In addition, fully sampled dynamic references are also unavailable at such temporal resolution, which limits supervised training. Self-supervision approaches, such as self-supervision via data undersampling (SSDU), address this limitation through k-space splitting for reconstruction and loss calculation[26] and have been applied to radial MRI[25]. Thus, the combination of deep subspace reconstruction with self-supervision is promising for time-resolved 4D GRASP MRI.

Beyond reconstruction performance, generalization across different applications has been a major challenge for deep-learning MRI reconstruction in general. Reconstruction models developed for specific organs or acquisition protocols may not generalize well to new applications not included in training[27–29]. This issue is particularly relevant to GRASP MRI, because the same technique can be applied to different organs and clinical applications from the brain to the lower abdomen[3,30] . As a result, application-specific deep-learning reconstruction would require multiple models for practical implementation, which limits its potential clinical translation.

GRASP MRI has been used clinically since 2013 at our institute, with tens of thousands of raw datasets collected across different organs, clinical protocols, and scanners[30]. The purpose of this work was to leverage this extensive data archive to develop DeepGrasp, an all-in-one deep learning reconstruction framework, for improving GRASP image quality at high acceleration rates while addressing the three challenges outlined above. The performance of DeepGrasp was evaluated across 8 GRASP applications with different spatial resolutions, temporal dynamics, acquisition durations, and acquisition schemes, including those with and without navigators, and was compared with that of conventional GRASP and GRASP-Pro. Preliminary results of this work were presented at the 2024-2026 ISMRM Annual Meetings[31–33] .

# 2. Methods

## 2.1 DeepGrasp Reconstruction Framework

DeepGrasp addresses three challenges in highly accelerated 4D stack-of-stars MRI: (1) temporal-basis estimation without navigators, (2) efficient reconstruction without fully sampled references, and (3) generalization across applications.

For highly accelerated time-resolved 4D MRI reconstruction, the continuously acquired stack-of-stars data were first sorted into dynamic frames, each from three consecutive spokes, corresponding to temporal resolutions of 0.37-1.5 s per 3D volume. Two acquisition schemes were used: (1) standard stack-of-stars without navigators (referred to as Type-1 acquisitions) and (2) navigator-enabled navi-stack-of-stars (referred to as Type-2 acquisitions). For Type-2 acquisitions, a 2D navigator at a 0° rotation angle was acquired after every two golden-angle imaging spokes, as described previously[11,13]. For Type-1 acquisitions, all three spokes from each frame were used for reconstruction. For Type-2 acquisitions, the navigator spoke in each frame was used for temporal basis estimation, while the other two imaging spokes were used for reconstruction. More details about data acquisition and data sorting are presented in **Supporting Information Figure S1**.

DeepGrasp reconstruction was performed in two stages, as shown in **Figure 1a**. In the first stage, a temporal basis was estimated using principal component analysis (PCA). For Type-1 acquisitions without navigators, a physics-guided spatiotemporal unrolled network (referred to as the low-resolution network hereafter) was trained to reconstruct low-spatial-resolution dynamic images from central k-space data, which were then used to estimate the temporal basis. For Type-2 acquisitions, the temporal basis was estimated directly from the acquired navigator data[11,13].

In the second stage, the estimated temporal basis was used to project the highly undersampled dynamic k-space data into a low-dimensional subspace. The number of subspace components was set to 10 based on our previous experience with GRASP-Pro reconstruction. A physics-guided deep subspace reconstruction network (referred to as the subspace network hereafter) was trained to reconstruct the full-spatial-resolution images directly in the subspace. Both the low-resolution network and the subspace network were jointly trained using data from different MRI applications and could be directly applied to new applications not included during training. The final time-resolved 4D image series was then obtained from the reconstructed spatial coefficient images and the corresponding temporal basis.

## 2.2 MRI Data and Acquisition

This IRB-approved study included a total of 331 3D stack-of-stars MRI raw datasets (22,168 image slices) across 8 T1-weighted dynamic MRI applications, including 7 adult applications (brain, neck, breast, liver, prostate, and lung DCE-MRI, and non-contrast liver 4D MRI) and one pediatric application (abdominal DCE-MRI). Pediatric DCE-MRI was also performed for abdominal imaging, but it was considered a separate application because of the distinct patient age group and smaller organ sizes compared to adults. Of these datasets, 146 were from males and 185 from females (mean ages = $53.6 \pm 18.3$ and $3.0 \pm 4.6$ years for adult and pediatric subjects, respectively at the time of scans). All data were acquired on 1.5T or 3T MRI scanners (Siemens Healthineers, Erlangen, Germany). Type-1 acquisitions were used for brain, neck, breast, prostate, lung, and pediatric DCE-MRI, while Type-2 acquisitions were used for liver DCE-MRI and non-contrast liver 4D MRI. Type-2 acquisitions were used for liver MRI mainly to enable more reliable temporal basis estimation in the presence of substantial respiratory motion, as demonstrated previously[11,13]. The dataset distribution and detailed acquisition parameters are summarized in **Supporting Information Figure S2**.

A total of 216 datasets from 5 applications (brain, neck, breast, and liver DCE-MRI, and non-contrast liver 4D MRI, referred to as development applications) were used for network training, and 80 datasets from the same 5 applications were used for held-out evaluation. Three applications (35 datasets in total, referred to as evaluation applications) were excluded from network training to evaluate model generalizability. Among these, 15 datasets (10 prostate, one lung, and 4 pediatric DCE-MRI) were used for evaluation, while the remaining 20 prostate datasets were reserved for an additional prostate-inclusive training experiment to validate the performance of generalization.

## 2.3 Joint Self-Supervised Subspace Reconstruction

To develop an all-in-one reconstruction model across heterogeneous MRI applications, the subspace network was jointly trained using the five development applications, including both Type-1 and Type-2 acquisitions.

### ***2.3.1 Subspace Network Architecture***

The subspace network reconstructed full-spatial-resolution dynamic images directly in a low-dimensional temporal subspace. For a dynamic image series with T frames, the subspace model represents the images as $m \approx U_k V_k$, where $U_k$ denotes the temporal basis with the K dominant components (K = 10 for all datasets in this study) and $V_k$ represents the corresponding *K* spatial coefficient images. The subspace reconstruction problem can be formulated as:

$$\widehat{V_k} = \underset{V_k}{\arg\min} \frac{1}{2} ||E(U_k V_k) - \sqrt{W} y||_2^2 + \lambda R(U_k V_k) \tag{1}$$

Before reconstruction, GRAPPA operator gridding (GROG) was applied to map the acquired non-Cartesian radial k-space data onto a Cartesian grid[34–36]. This enabled the use of an FFT-based encoding operator and efficient training and reconstruction. In Equation 1, $y$ denotes the GROG-gridded multi-coil k-space data, $E = \sqrt{W}MFC$ is the encoding operator, in which $C$ represents the coil sensitivity maps, $F$ denotes the Fourier transform, $M$ is the k-space sampling mask, and $W$ represents the GROG weights [34]. The first term enforces consistency with the acquired data. $R$ denotes a regularization function with weight $\lambda$. The final dynamic image series is obtained from the reconstructed coefficient images and their temporal basis.

Based on this formulation, the subspace network used a physics-guided unrolled architecture with 12 reconstruction blocks[37]. Each block combined a multi-coil data-consistency update with a spatial CNN for learned regularization. The coefficient images were updated as

$$V_k^{i+1} = V_k^i - \eta^i (U_k^T E^H E U_k V_k^i - V_k^0) - \text{CNN}^i \left( V_k^i \right) \tag{2}$$

Here, $V_k^i$ denotes the coefficient images at block $i$, $\eta^i$ is the learned step size, and $\text{CNN}^i$ denotes the learned regularization update. The initial coefficient images $V_k^0$ were calculated by projection of the weighted adjoint reconstruction into the temporal subspace, $V_k^0 = U_k^T E^H \sqrt{W} y$, where $E^H$ denotes the adjoint encoding operator. Coil sensitivity maps were estimated from the time-averaged multi-coil k-space data with a separate 2D U-Net[37].

The temporal basis-projected sampling and GROG weights in the data-consistency operator $U_k^T E^H E U_k$ were precomputed and reused across the 12 reconstruction blocks. Thus, each block operated on $K$ spatial coefficient images rather than the full dynamic series. The network architecture is shown in the **Supporting Information Figure S3**.

### *2.3.2 Self-Supervised Training in Subspace*

The network was trained directly from undersampled k-space data using a self-supervised approach without fully sampled reference images, as shown in **Figure 1b**. Specifically, the acquired k-space samples were randomly split into two disjoint subsets along each radial readout (Set A and Set B)[26,38–40]. Both subsets were separately projected into the low-dimensional subspace using the corresponding temporal basis. The subspace k-space data from Set A served as the network input, while Set B was used to calculate a data-consistency loss between the acquired and network-predicted k-space data. The network was optimized using a normalized mixed L1-L2 loss[26,39].

For each training sample, a split ratio between 0.3 and 0.99 was randomly selected and applied to all radial readouts to generate Set A and Set B[38,39]. The normalized mixed L1-L2 loss compared the network prediction from Set A with the withheld Set B data using the corresponding encoding operator, including the Set B sampling mask and GROG weights. K-space splitting was used only during training.

## 2.4 Temporal Frame-Adaptive Training

GRASP allows flexible acquisition durations, but the resulting variable temporal frame numbers can be a challenge for deep reconstruction models. We developed a temporal frame-adaptive training strategy for DeepGrasp to accommodate variable acquisition durations with a single model.

With temporal frame-adaptive training, the number of frames ($T_s$) was randomly selected between 70 and the total number of available frames ($T$) for each dataset at every training update. Only the first ($T_s$) consecutive frames were used, while the subsequent frames were excluded. This truncated acquisition simulated different durations without altering the original temporal order or temporal resolution. The lower limit of 70 frames was empirically selected to allow variable-length training even for the shortest development datasets, which contained 93 frames.

For each selected temporal length, the temporal basis was re-estimated using only the corresponding frames. The Set A and Set B data were then projected into the updated subspace, and the temporal basis-dependent data-consistency operator was recalculated for each training update. The number of subspace components was fixed at 10 regardless of the selected temporal length. The subspace network was trained for 200 epochs. During inference, the temporal basis was estimated from the complete acquisition without temporal truncation. K-space splitting was not performed, and all imaging spokes were used for the final subspace reconstruction.

## 2.5 Temporal Basis Estimation

The joint subspace reconstruction required a temporal basis to capture temporal changes related to motion and/or contrast enhancement. The temporal basis was estimated differently for acquisitions with and without navigators. For Type-2 acquisitions, the temporal basis was estimated directly from the navigator data acquired with the imaging data[11,13]. The navigator-derived temporal basis was then used to construct a low-rank subspace for image reconstruction.

For Type-1 acquisitions without navigators, the temporal basis was estimated from low-spatial-resolution dynamic images reconstructed from the central region of radial k-space, which has a lower effective undersampling rate. However, the accuracy of this intermediate reconstruction is critical because any error in the reconstructed low-spatial-resolution images can propagate through the estimated temporal basis to the final reconstructed images. In our original demonstration of GRASP-Pro, this intermediate step was performed using standard GRASP reconstruction[8]. However, standard GRASP could not reliably reconstruct dynamic images from as few as 2-3 spokes per frame, even at low spatial resolution.

In this work, we used the low-resolution network (**Figure 1a**) to reconstruct low-spatial-resolution dynamic images (matrix size = $96 \times 96$) from central k-space for temporal basis estimation. Due to the lack of fully sampled training references, a straightforward approach would be to train the low-resolution network directly using self-supervised learning. However, direct self-supervised reconstruction of the entire dynamic image series from only 2-3 spokes per frame is challenging because of the extremely high undersampling rate without a pre-estimated temporal basis.

We therefore developed a new strategy to address this challenge, as presented in **Figure 2**. The low-resolution network was trained in three steps to estimate temporal bases from highly undersampled radial data without navigators.

**Step 1: Pseudo-reference generation.** An auxiliary subspace network was trained on Type-2 liver data using the self-supervised k-space split approach described in Section 2.3.2. The temporal bases were estimated from the acquired navigators, which provided more reliable temporal information than the highly undersampled imaging spokes alone. The trained auxiliary network then reconstructed low-resolution dynamic images from the two imaging spokes per frame, with the navigator-derived temporal bases. These reconstructed images served as pseudo-references for the next step.

**Step 2: Supervised pre-training.** The low-resolution network was trained using the central k-space data from the same Type-2 liver acquisitions, with only two imaging spokes per frame and no navigator input. The pseudo-references generated in the first step served as training targets. Type-2 liver data were used because the navigator-derived temporal bases allowed relatively reliable pseudo-references to be generated. Although the anatomy and contrast dynamics differed from those of the Type-1 applications, this supervised stage provided an initial network for reconstruction of low-resolution dynamic images from highly undersampled radial data.

**Step 3: Self-supervised fine-tuning.** The pre-trained low-resolution network was further trained on Type-1 brain, neck, and breast DCE-MRI data using two imaging spokes per frame. Specifically, the middle imaging spoke of each original three-spoke Type-1 frame was excluded, and the other two spokes were used to match the two-spoke input configuration of supervised pre-training. Without navigators or fully sampled references, the network was optimized using the self-supervised k-space split approach described in Section 2.3.2, together with a temporal total variation constraint. During fine-tuning, only the last reconstruction block was updated, while all other network parameters were kept frozen. This step adapted the network to different anatomy and contrast dynamics while maintaining the same two-spoke input setting. The same two-spoke input configuration was also used at inference for temporal basis estimation in Type-1 acquisitions.

Temporal frame-adaptive training was applied during both supervised pre-training and self-supervised fine-tuning. During supervised pre-training (Step 2), the maximum number of temporal frames was limited to 400 to reduce GPU memory consumption. The auxiliary subspace network and supervised pre-training each used 200 epochs, followed by 70 epochs of self-supervised fine-tuning. The architecture of the low-resolution network used in the second and third steps is shown in the **Supporting Information Figure S4**.

The three unseen evaluation applications (prostate, lung, and pediatric DCE-MRI) were excluded from all low-resolution network training. Both trained networks were applied without retraining or fine-tuning to Type-1 datasets, including these three applications.

## 2.6 Network Architecture and Implementation Details

Both the low-resolution network and the subspace network were implemented using physics-guided unrolled architectures[37]. Each network consisted of multiple reconstruction blocks that combined learned regularization with multi-coil data-consistency updates. Coil sensitivity maps were jointly estimated from time-averaged k-space data, as implemented[37].

The subspace network used 12 unrolled blocks with spatial CNNs and precomputed subspace-projected data-consistency operators. The low-resolution network, which needed to operate on full dynamic image series, used six blocks to reduce the GPU memory demand.

All networks were implemented in PyTorch and optimized using the Adam algorithm[41]. Model training was performed on a server equipped with four NVIDIA A100 GPUs (80 GB each), with a batch size of 1. The DeepGrasp framework, including the low-resolution network and the subspace network, contained a total of 54.47 million parameters. The complete DeepGrasp training took about one week.

## 2.7 Experimental Setup

Four experiments were designed to evaluate the reconstruction performance, cross-application generalization, and training strategies of DeepGrasp.

### *Experiment 1: Evaluation of Reconstruction Performance*

The all-in-one DeepGrasp model was compared with conventional GRASP and GRASP-Pro reconstruction for all 8 MRI applications, including the three evaluation applications (prostate, lung, and pediatric DCE-MRI) excluded from network training. DeepGrasp and GRASP-Pro reconstructions were performed with the same temporal resolution using 2-3 imaging spokes per frame. For Type-1 acquisitions, standard GRASP with 55 spokes per frame was also included as a reference at lower temporal resolution. For Type-2 liver acquisitions, only GRASP-Pro was used for comparison because standard GRASP reconstruction at lower temporal resolution suffers from intraframe motion blurring for liver MRI[13]. GRASP-Pro reconstruction for Type-1 datasets was performed using a temporal basis estimated from an intermediate GRASP reconstruction[8].

Two radiologists (15 and 6 years of post-fellowship experience in oncological imaging) blinded to the reconstruction methods independently assessed 95 held-out datasets, including brain ($n = 20$), neck ($n = 15$), breast ($n = 15$), liver ($n = 10$), prostate ($n = 10$), lung ($n = 1$), pediatric DCE-MRI ($n = 4$), and non-contrast liver 4D MRI ($n = 20$). They scored image quality, artifact suppression, vessel/edge sharpness, and lesion conspicuity (when applicable) on a five-point Likert scale (5-1: excellent-non-diagnostic). The assessment used arterial and post-contrast DCE-MRI phases and expiration and inspiration phases for non-contrast liver 4D MRI. Standard GRASP was assessed only at the post-contrast phase in 65 Type-1 datasets because its longer temporal footprint precluded matched arterial-phase assessment. This resulted in 445 3D volumes for reader evaluation, including 190 from DeepGrasp, 190 from GRASP-Pro, and 65 from standard GRASP. NUFFT signal-time curves served as surrogate temporal references[1]. Reconstruction times were measured on one NVIDIA A100 GPU. Reader scores were compared using the Wilcoxon signed-rank test, and quadratic-weighted kappa was used to assess inter-reader agreement (0.41-0.60 moderate, 0.61-0.80 substantial, and 0.81-1.00 almost perfect).

### ***Experiment 2: Evaluation of Cross-Application Generalization***

The cross-application generalization of the all-in-one DeepGrasp model was evaluated in two settings. First, the joint model was compared with five application-specific models trained separately on brain, neck, breast, and liver DCE-MRI, and non-contrast liver 4D MRI. The models were compared both within and across applications.

To assess generalization to an unseen application, a prostate-inclusive joint model was trained by adding 20 prostate DCE-MRI datasets to the original training data for both networks. The original and prostate-inclusive joint models were compared on the same 10 held-out prostate datasets, and the same two radiologists assessed image quality as in Experiment 1. This tested whether prostate data were necessary for network training to achieve comparable prostate reconstruction performance.

### ***Experiment 3: Evaluation of Temporal Frame-Adaptive Training***

Temporal frame-adaptive training was compared with fixed-frame training without temporal truncation. Both strategies used identical datasets, network architectures, loss functions, and optimization settings for both networks. Performance was evaluated with original and shortened acquisition lengths to assess generalization to different frame counts.

### ***Experiment 4: Evaluation of Temporal Basis Estimation Strategy***

The proposed low-resolution network strategy (Pretrain + SSL FT) was compared with self-supervised training alone (SSL only) and supervised pre-training alone (Pretrain only). SSL only used Type-1 data and k-space splitting without pre-estimated bases, while Pretrain only used navigator-derived pseudo-references from Type-2 liver data. Each strategy was followed by an independently trained subspace network with identical settings. Low-resolution images, final reconstructions, and temporal signal curves were compared.

# 3. Results

## 3.1 Evaluation of Reconstruction Performance

**Figure 3** presents representative DeepGrasp images in all 8 applications with 2-3 imaging spokes per frame, corresponding to temporal resolutions of 0.37-1.5 s per 3D volume. Compared to NUFFT reconstruction, DeepGrasp substantially reduced undersampling artifacts and yielded clear anatomical details in all applications, including 3 evaluation applications unseen during training (prostate, lung, and pediatric DCE-MRI).

**Figures 4 and 5** compare DeepGrasp with GRASP-Pro at the same temporal resolution. For Type-1 brain, neck, and breast DCE-MRI (**Figure 4**), DeepGrasp yielded sharper anatomical details and reduced artifacts, while the vessel signal-time curves showed better correspondence to the NUFFT references, particularly during the first-pass contrast-enhancement phase. Similar improvements in image quality were observed for Type-2 liver DCE-MRI (**Figure 5a**). For non-contrast liver 4D MRI (**Figure 5b**), DeepGrasp yielded cleaner anatomical structures at both inspiration and expiration, with respiratory motion patterns comparable to GRASP-Pro in the x-t profiles. Additional comparisons with standard GRASP (55 spokes/frame) for brain, neck, and breast DCE-MRI are shown in **Supporting Information Figure S5**. Comparisons with GRASP and GRASP-Pro for the three evaluation applications not included during training are presented in **Supporting Information Figure S6**.

**Figure 6a** summarizes the reader scores for all applications. Compared to GRASP-Pro, DeepGrasp achieved significantly higher scores for overall image quality (4.31 vs. 3.35, $P < 0.001$), artifact suppression (4.21 vs. 3.35, $P < 0.001$), vessel/edge sharpness (4.32 vs. 3.36, $P < 0.001$), and lesion conspicuity when applicable (4.46 vs. 3.41, $P < 0.001$). DeepGrasp also achieved comparable or higher post-contrast scores than standard GRASP with 55 spokes per frame, despite the much higher temporal resolution. Reconstruction times were 0.50-1.28 s per slice for DeepGrasp, compared to 30.7-98.9 s for GRASP-Pro and 3.78-10.3 s for standard GRASP, corresponding to ~41-77-fold and ~5-8-fold reductions, respectively (**Supporting Information Figure S7**). For inter-reader agreement, the kappa value was 0.464 for overall image quality, 0.426 for artifact suppression, 0.471 for vessel/edge sharpness, and 0.524 for lesion conspicuity.

Additional dynamic comparisons are provided in the **Supporting Information Movies (Movies 1-5)** to better illustrate differences in reconstruction artifacts and temporal image quality.

## 3.2 Evaluation of Cross-Application Generalization

**Figure 7** compares the joint DeepGrasp model with application-specific models for brain DCE-MRI and non-contrast liver 4D MRI. For brain DCE-MRI (**Figure 7a**), the joint model achieved image quality comparable to that of the brain-specific model, with similar anatomical details and vessel enhancement curves. In contrast, using the liver DCE-MRI and non-contrast liver 4D MRI models for brain DCE-MRI reconstruction showed reduced image quality and compromised contrast enhancement curves. Similarly, for non-contrast liver 4D MRI (**Figure 7b**), the joint model achieved comparable performance to the corresponding application-specific model, while using the brain and breast DCE-MRI models for reconstruction yielded reduced image quality (red arrow) and residual noise. Similar comparisons for neck, breast, and liver DCE-MRI are presented in **Supporting Information Figure S8**.

**Figure 8** shows a representative case from the 10 held-out prostate DCE-MRI datasets, comparing the original joint model trained without prostate data with the prostate-inclusive joint model. Both models yielded comparable image quality in different contrast phases, with similar anatomical details and vessel and prostate signal-time curves. Reader scores were also comparable between the two models without significant difference ($P>0.05$) for all assessment categories, as shown in **Figure 6b**. An additional comparison showed that using liver DCE-MRI-specific model for prostate DCE-MRI reconstruction generated noticeable artifacts, particularly in the pre-contrast and arterial phases, while the joint model yielded cleaner images with more consistent anatomical details (**Supporting Information Figure S9**). These results demonstrated that our joint model could generalize to prostate DCE-MRI without including prostate data during training.

## 3.3 Evaluation of Temporal Frame-Adaptive Training

**Figure 9** compares the joint DeepGrasp models trained with and without temporal frame-adaptive training for brain, neck, and breast DCE-MRI. Both models achieved comparable image quality with the original acquisition lengths of 147, 180, and 93 frames, respectively. However, when the acquisitions were shortened to 100, 60, and 50 frames, the model trained without frame adaptation showed substantial artifacts and loss of anatomical details (see also **Supporting Information Movie 6**). In contrast, the frame-adaptive model yielded comparable image quality for different acquisition durations. Importantly, the 60- and 50-frame images were shorter than the minimum (70 frames) seen during training, and the temporal frame-adaptive model still maintained image quality. Additional comparisons for Type-2 liver MRI are shown in **Supporting Information Figure S10**.

### 3.4 Evaluation of Temporal Basis Estimation Strategy

**Figure 10** compares three temporal basis estimation strategies (SSL alone, Pretrain alone, and Pretrain + SSL FT) for brain DCE-MRI. SSL alone yielded residual artifacts (more apparent in **Supporting Information Movie 7**), while Pretrain alone yielded inaccurate vessel signal-time curves, suggesting limited generalization of temporal basis estimation from Type-2 liver data to brain DCE-MRI. The combined strategy yielded reduced artifacts in the low-resolution reconstructions (**Figure 10a**), which resulted in cleaner high-resolution reconstructions (**Figure 10b**) and vessel signal-time curves that more closely matched those derived from the NUFFT images. Reconstruction errors from the two separate strategies propagated from the low-resolution images to the final reconstructions. Similar improvements were observed for neck and breast DCE-MRI (**Supporting Information Figures S11 and S12**).

## 4. Discussion

GRASP has been demonstrated for a wide range of clinical applications[3,30]. Its extension GRASP-Pro further enabled sub-second time-resolved 4D MRI through low-rank subspace reconstruction[8]. Such temporal resolution reduces intraframe respiratory motion blur in abdominal MRI without explicit motion compensation[10,11,13,42]. In other organs, such as the brain, neck, and breast, it can capture rapid first-pass enhancement for potential quantitative perfusion analysis[43–49], while also providing images for qualitative assessment. However, despite promising initial clinical studies[13], iterative reconstruction remains computationally demanding, and temporal-basis estimation without navigators remains difficult. This study developed DeepGrasp, a generalizable all-in-one framework to address these limitations and facilitate broader clinical use of highly accelerated time-resolved 4D GRASP MRI. Specifically, we addressed three major challenges, including (1) generalization of a deep learning model to heterogeneous GRASP applications with different acquisition configurations, (2) reliable temporal basis estimation from acquisitions without navigators, and (3) efficient and high-quality reconstruction of long dynamic image series while accommodating different acquisition durations.

## 4.1 All-in-One Reconstruction Across Heterogeneous MRI Applications

A major contribution of DeepGrasp is its potential to reconstruct time-resolved 4D MRI across different applications using a single jointly trained model. Although deep learning has been extensively investigated for MRI reconstruction, many existing studies have focused on reconstruction performance within individual applications, with relatively less attention to generalization across different applications[15,19,20,22]. In our experiments, the joint model achieved reconstruction performance comparable to the corresponding application-specific models when evaluated on their respective applications. In contrast, application-specific models showed reduced image quality when applied to other applications, while the joint model maintained good performance. More importantly, after training on five development applications, DeepGrasp was successfully applied to three applications not included during training without application-specific retraining or fine-tuning. The original joint model also achieved reader scores similar to those of the prostate-inclusive joint model on the same held-out prostate datasets, despite having no prostate data during training.

In DeepGrasp, temporal basis estimation is separate from joint subspace reconstruction. This is important as different MRI applications may have substantially different temporal dynamics, such as contrast enhancement and respiratory motion. By estimating the temporal basis first for each dataset, DeepGrasp can represent these different temporal dynamics while using the same jointly trained subspace network for image reconstruction. For acquisitions without navigators, a joint low-resolution network was trained across different applications for temporal basis estimation. Such an all-in-one approach could reduce the need to develop and maintain separate reconstruction models for individual clinical applications.

## 4.2 Temporal Frame-Adaptive Training for Variable Acquisition Durations

Variable acquisition duration is a key advantage of GRASP but also brings challenges in deep learning reconstruction models trained with fixed frame counts. In this work, temporal frame-adaptive training was proposed to address this challenge as a major component of DeepGrasp. Our results showed that it improved reconstruction robustness for acquisitions with different numbers of frames, especially Type-1 data without navigators. Importantly, image quality was also preserved even below the minimum frame count used during training, as presented in the Results Section 3.3.

## 4.3 Temporal Basis Estimation Without Navigators

Another major technical innovation of DeepGrasp is the multi-step training strategy for temporal basis estimation in GRASP acquisitions without navigators. In conventional GRASP-Pro, the temporal basis is estimated from intermediate low-spatial-resolution dynamic images reconstructed using standard GRASP. However, this approach becomes unreliable at high temporal resolutions with only 2-3 spokes per frame, even at low spatial resolution (**Supporting Information Movies 2-3**). To address this challenge, we trained a low-resolution network combining supervised pre-training using navigator-derived pseudo-references from Type-2 data with self-supervised fine-tuning on Type-1 data. Our results showed that self-supervised training alone resulted in residual artifacts, while pre-training alone yielded deviations in temporal signal curves, which indicated insufficient generalization from Type-2 liver data to other applications. The combination of both steps improved low-spatial-resolution reconstruction quality and more accurately preserved temporal signal changes, therefore improving the final reconstructions. Importantly, the low-resolution network is also a jointly trained model that can be directly applied to new applications without additional fine-tuning or navigator data.

## 4.4 Reconstruction Performance and Efficiency at High Acceleration Rates

With these technical advances discussed above, DeepGrasp demonstrated improved image quality compared to GRASP-Pro at the same high temporal resolution of 2-3 imaging spokes per frame, while achieving image quality comparable to or better than conventional GRASP in the post-contrast phases, despite its substantially higher temporal resolution. Reconstruction was ~41-77 times faster than GRASP-Pro and ~5-8 times faster than conventional GRASP. These results represent an important step towards the ultimate clinical translation of sub-second time-resolved 4D MRI by combining high temporal resolution, image quality, and clinically practical reconstruction speed.

## 4.5 Limitations and Future Work

This study has several limitations warranting discussion. First, the number of datasets in some evaluation applications was limited, particularly lung DCE-MRI ($n = 1$) and pediatric DCE-MRI ($n = 4$), primarily because lung MRI is not part of routine clinical practice and access to pediatric imaging data is more restricted at our institute. Further validation with larger independent datasets is needed. Second, although DeepGrasp was evaluated across multiple MRI applications, acquisition parameters, and scanner platforms, all datasets were acquired at a single institute using scanners from one vendor. Generalization of DeepGrasp across institutes and vendors was beyond the scope of this study, which focused primarily on generalization across different MRI applications and acquisition configurations. Third, fully sampled dynamic reference images were not available at the high temporal resolutions evaluated in this study. Time-averaged images and NUFFT reconstructions were used as surrogate spatial and temporal references, respectively, based on experiences from prior studies[1]. However, time-averaged images may suffer from motion blurring, while highly undersampled NUFFT reconstructions may not best represent the underlying temporal dynamics. Fourth, although image quality and lesion conspicuity were evaluated by experienced radiologists, the impact of DeepGrasp on diagnostic accuracy was not assessed. Fifth, given the broad range of MRI applications included in this study, the evaluation primarily focused on qualitative image assessment. Future work will extend DeepGrasp to quantitative imaging that can benefit from high temporal resolution. Finally, this was a retrospective study, and future prospective studies are needed to evaluate the clinical utility and translational potential of DeepGrasp.

## 5. Conclusion

In summary, this work developed DeepGrasp, an all-in-one framework for highly accelerated time-resolved 4D MRI reconstruction across different GRASP applications. By jointly training a deep subspace network, DeepGrasp achieved high-quality and efficient reconstruction for different applications, including applications not included during network training without additional retraining or fine-tuning. The proposed framework also accommodated different acquisition durations and enabled reconstruction of data acquired without navigators. It has the potential to improve GRASP MRI performance in clinical practice.

## Acknowledgment

This work was supported in part by the NIH (R01EB030549 and P41EB017183) and was performed under the rubric of the Center for Advanced Imaging Innovation and Research (CAI2R), an NIBIB National Center for Biomedical Imaging and Bioengineering. ChatGPT (OpenAI, CA, USA) was used to assist with grammar correction and improvement of readability.

## Conflict of Interest

Li Feng and Hersh Chandarana are co-inventors of a patent on the GRASP MRI techniques. Hersh Chandarana receives research support from Siemens Healthineers under an institutional master research agreement and travel and speaker bureau support from Siemens Healthineers.

# Figures

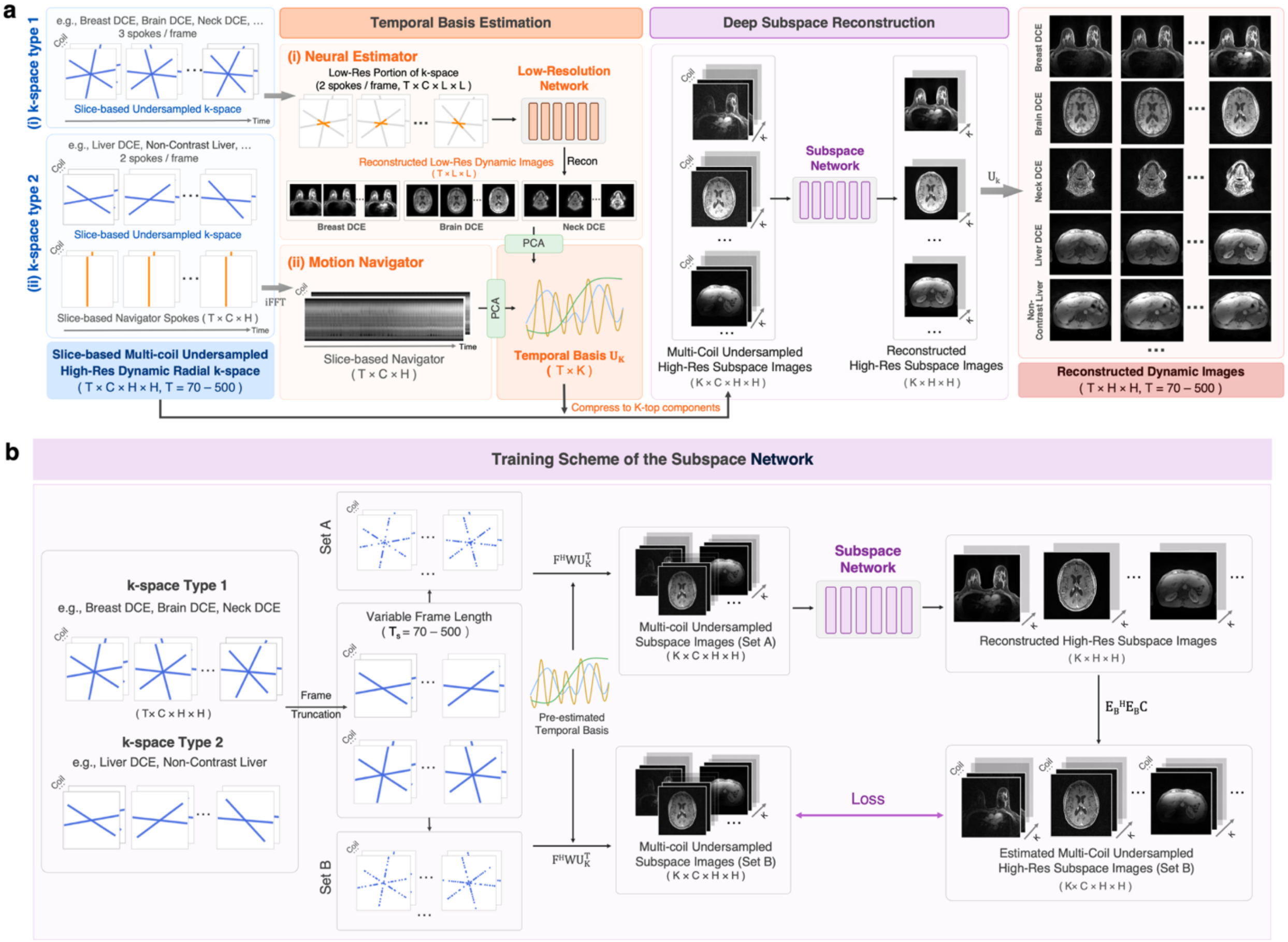

**Figure 1:** (a) The overall training pipeline of DeepGrasp for Type-1 and Type-2 acquisitions. A temporal basis was estimated from the low-resolution network for Type-1 data or directly from navigators for Type-2 data, followed by deep subspace reconstruction. (b) Joint self-supervised training of the subspace network with k-space splitting and temporal frame-adaptive training. The number of temporal frames varied from 70 to 500 for each training update to accommodate different acquisition durations.

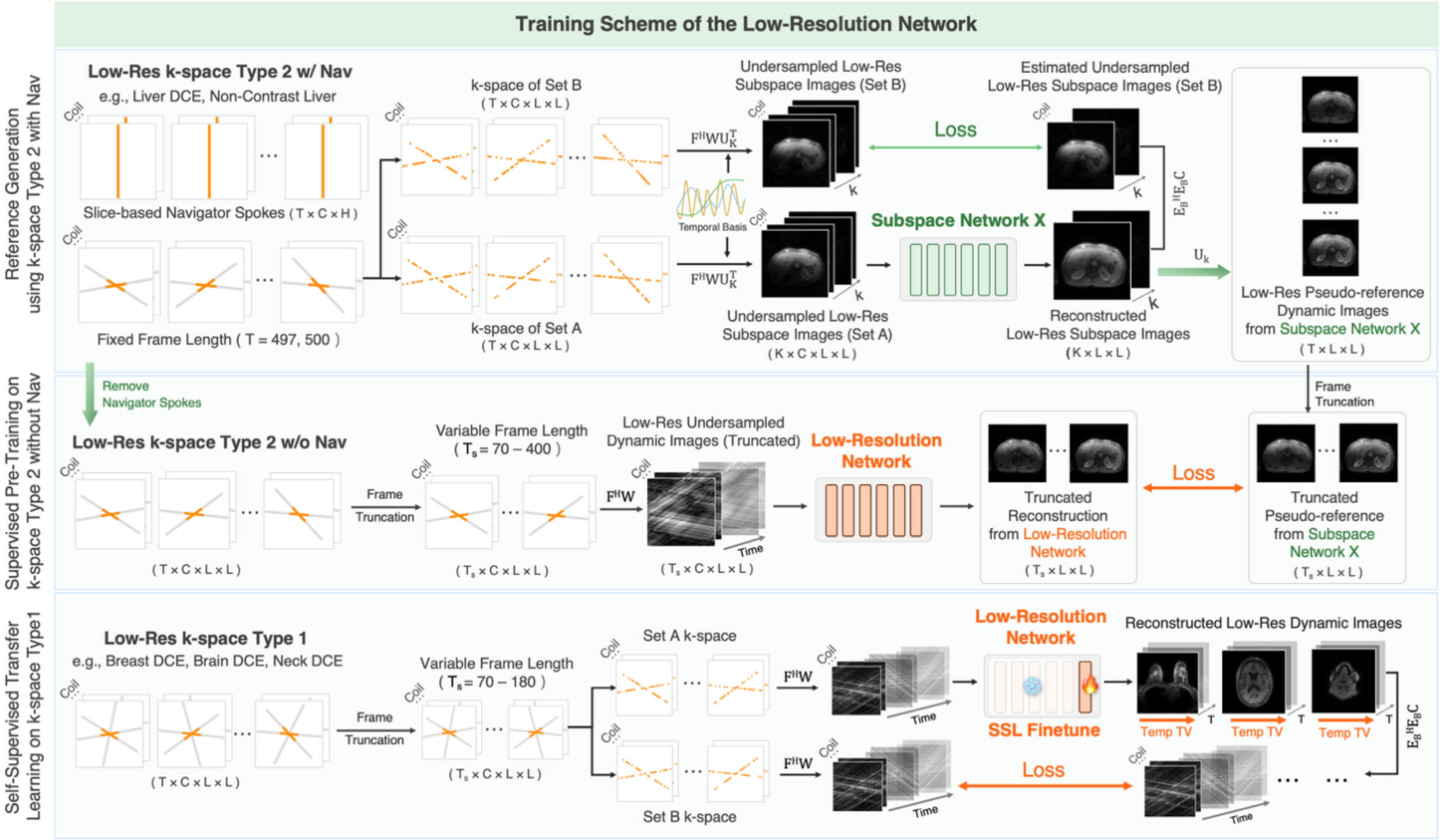

**Figure 2:** The three-step training strategy for the low-resolution network. First, pseudo-references were generated from Type-2 liver data using an auxiliary subspace network with navigator-derived temporal bases. Second, the low-resolution network was pre-trained using two imaging spokes per frame without navigator input using supervised learning. Third, the network was fine-tuned on Type-1 acquisitions with self-supervised training.

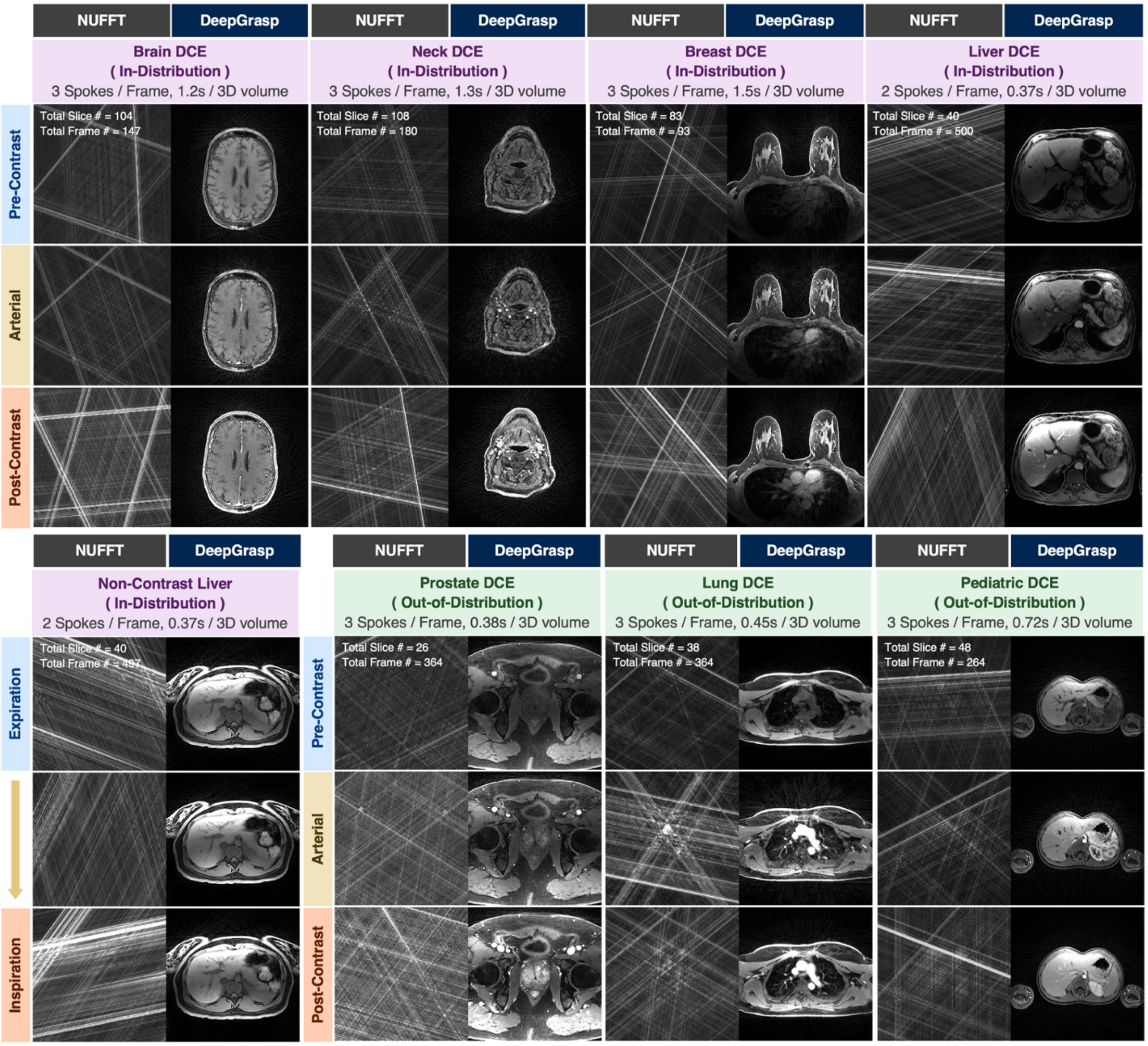

**Figure 3:** Representative DeepGrasp images for all 8 MRI applications with 2-3 imaging spokes per frame along with corresponding NUFFT results. Five development applications were included in the network training, while three evaluation applications (prostate, lung, and pediatric DCE-MRI) were not included in training. DeepGrasp substantially reduced undersampling artifacts and yielded clear anatomical structures in all applications.

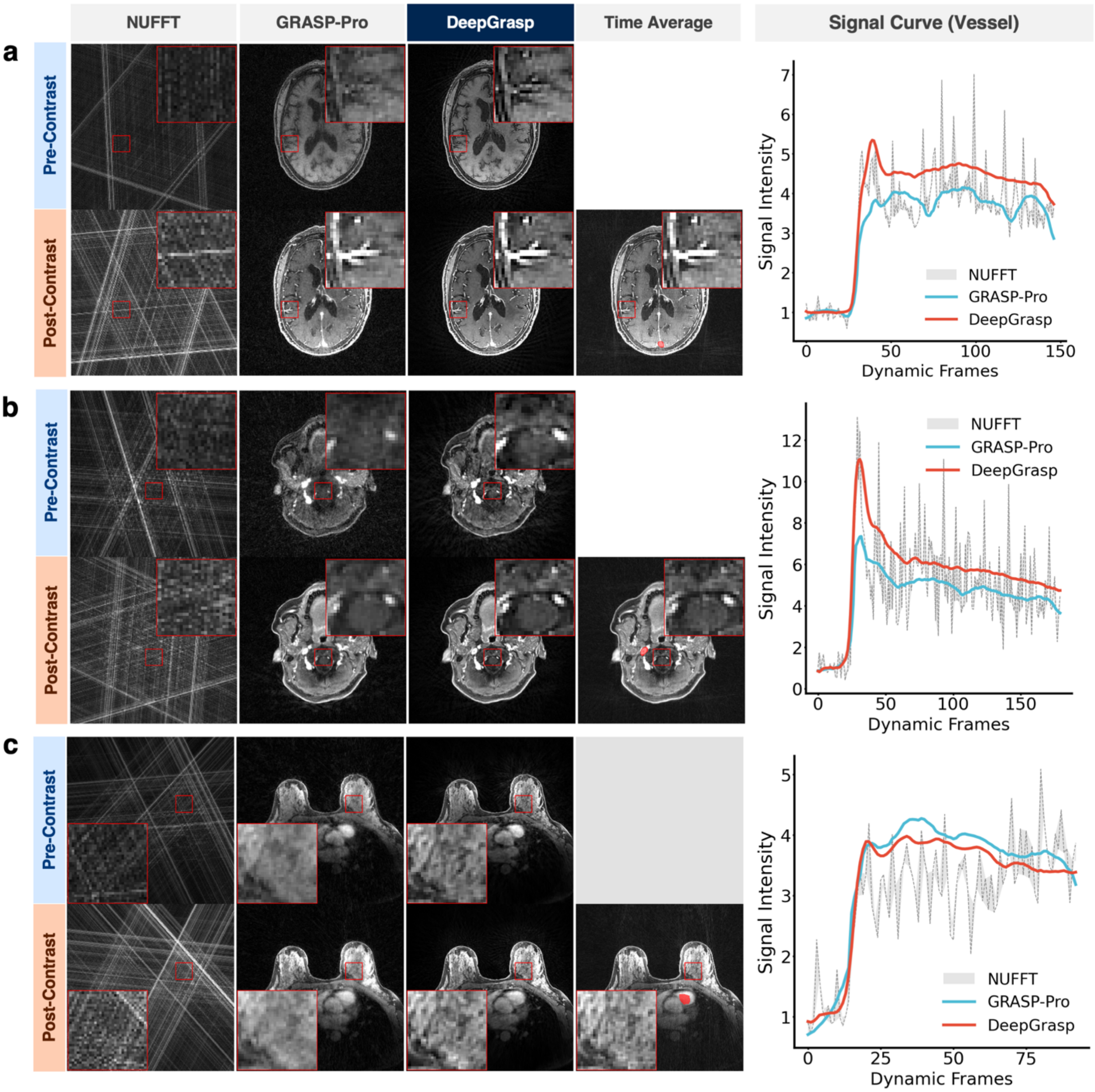

**Figure 4:** Comparison of DeepGrasp and GRASP-Pro at the same temporal resolution for (a) brain, (b) neck, and (c) breast DCE-MRI. Vessel signal-time curves were derived from vessel regions marked in red. DeepGrasp yielded sharper anatomical details with reduced artifacts, while the vessel signal-time curves showed closer correspondence to the NUFFT images, particularly during the first-pass contrast-enhancement phase.

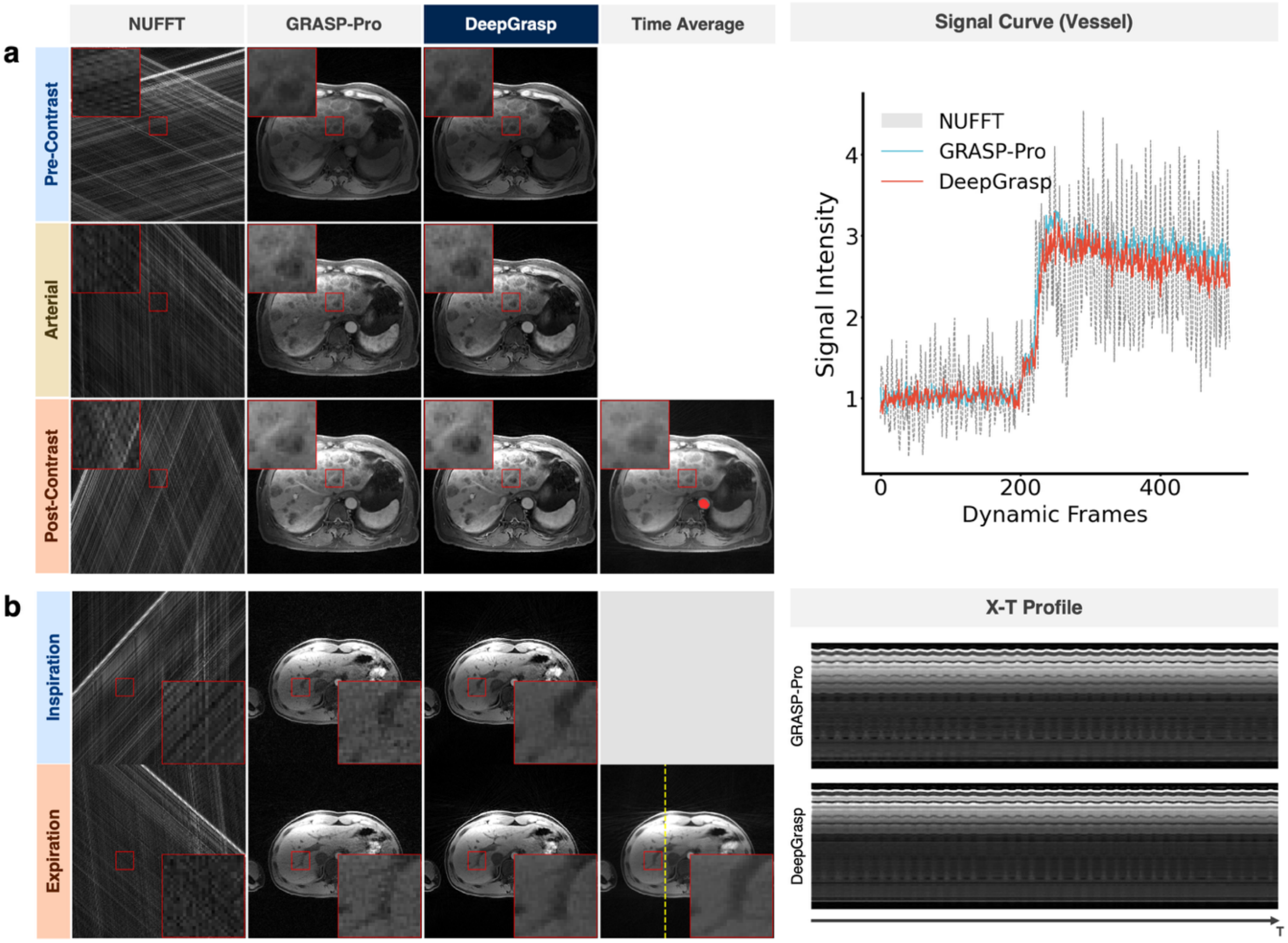

**Figure 5:** Comparison of DeepGrasp and GRASP-Pro for Type-2 liver MRI. (a) Liver DCE-MRI at pre-contrast, arterial, and post-contrast phases, with corresponding vessel signal-time curves. (b) Non-contrast liver 4D MRI at expiration and inspiration with corresponding x-t profiles. DeepGrasp improved anatomical details and reduced artifacts compared to GRASP-Pro, while preserving contrast enhancement and respiratory motion patterns.

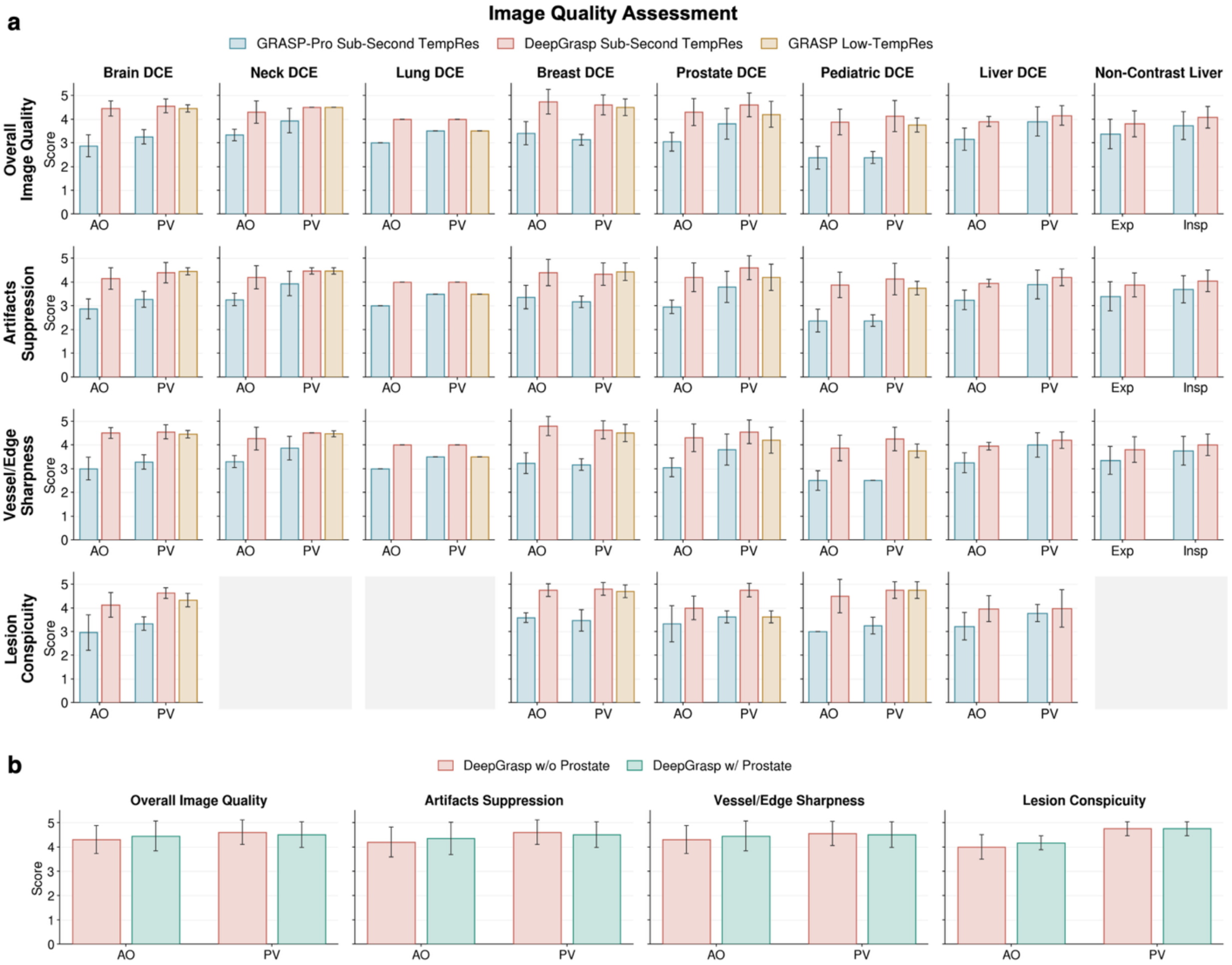

**Figure 6:** (a) Reader scores for overall image quality, artifact suppression, vessel/edge sharpness, and lesion conspicuity for all 8 MRI applications. DeepGrasp and GRASP-Pro were compared at the same temporal resolution, and standard GRASP was reconstructed with 55 spokes per frame. (b) Reader scores for overall image quality, artifact suppression, vessel/edge sharpness, and lesion conspicuity for the original joint model trained without prostate data and the prostate-inclusive joint model. The two models received similar scores for all 4 assessment categories.

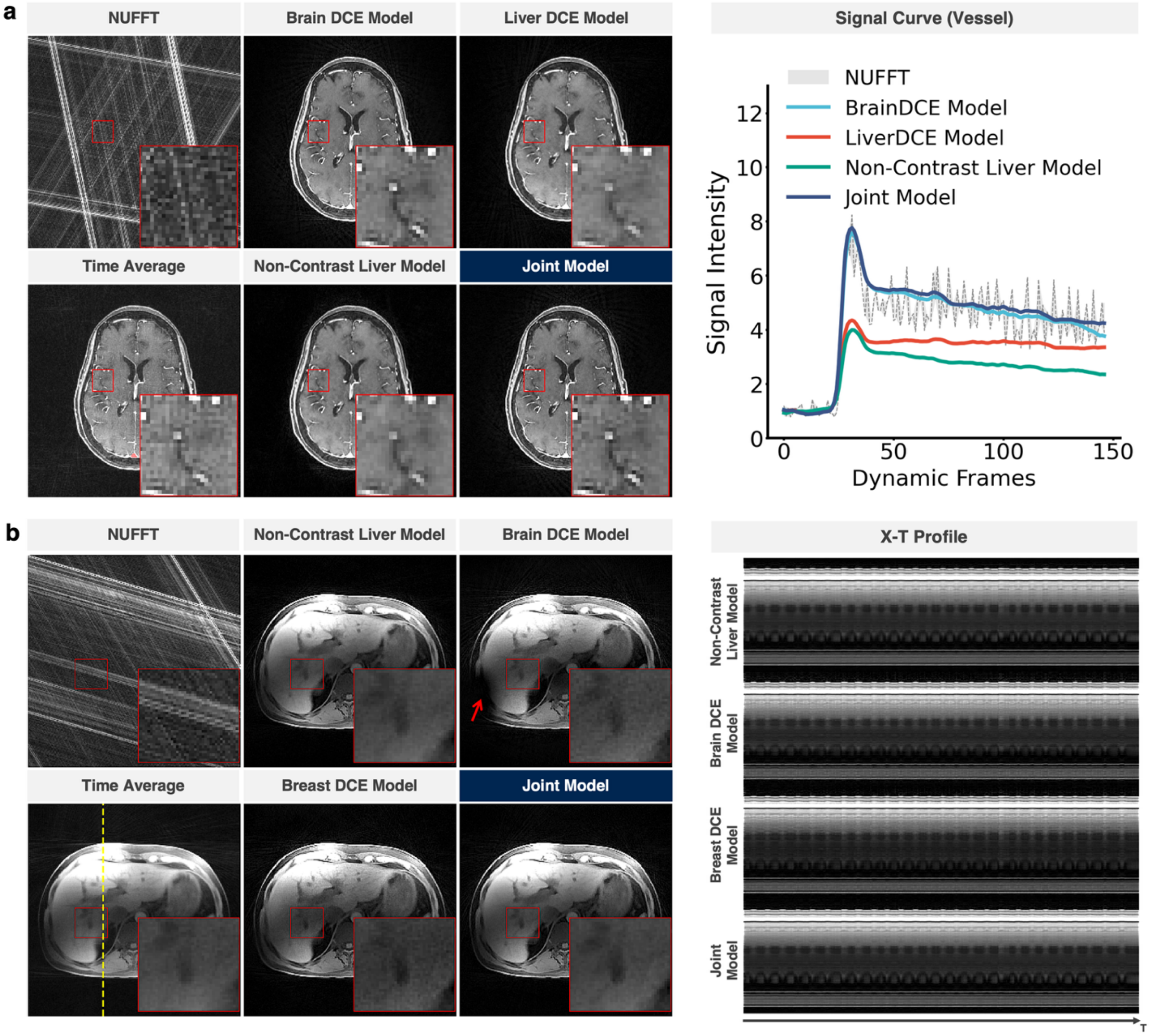

**Figure 7:** Comparison of the joint DeepGrasp model with different application-specific models for (a) brain DCE-MRI and (b) non-contrast liver 4D MRI. The joint model achieved image quality and temporal profiles comparable to those of the corresponding application-specific models. In contrast, application-specific models from other applications yielded more visible artifacts and/or distorted temporal signal profiles.

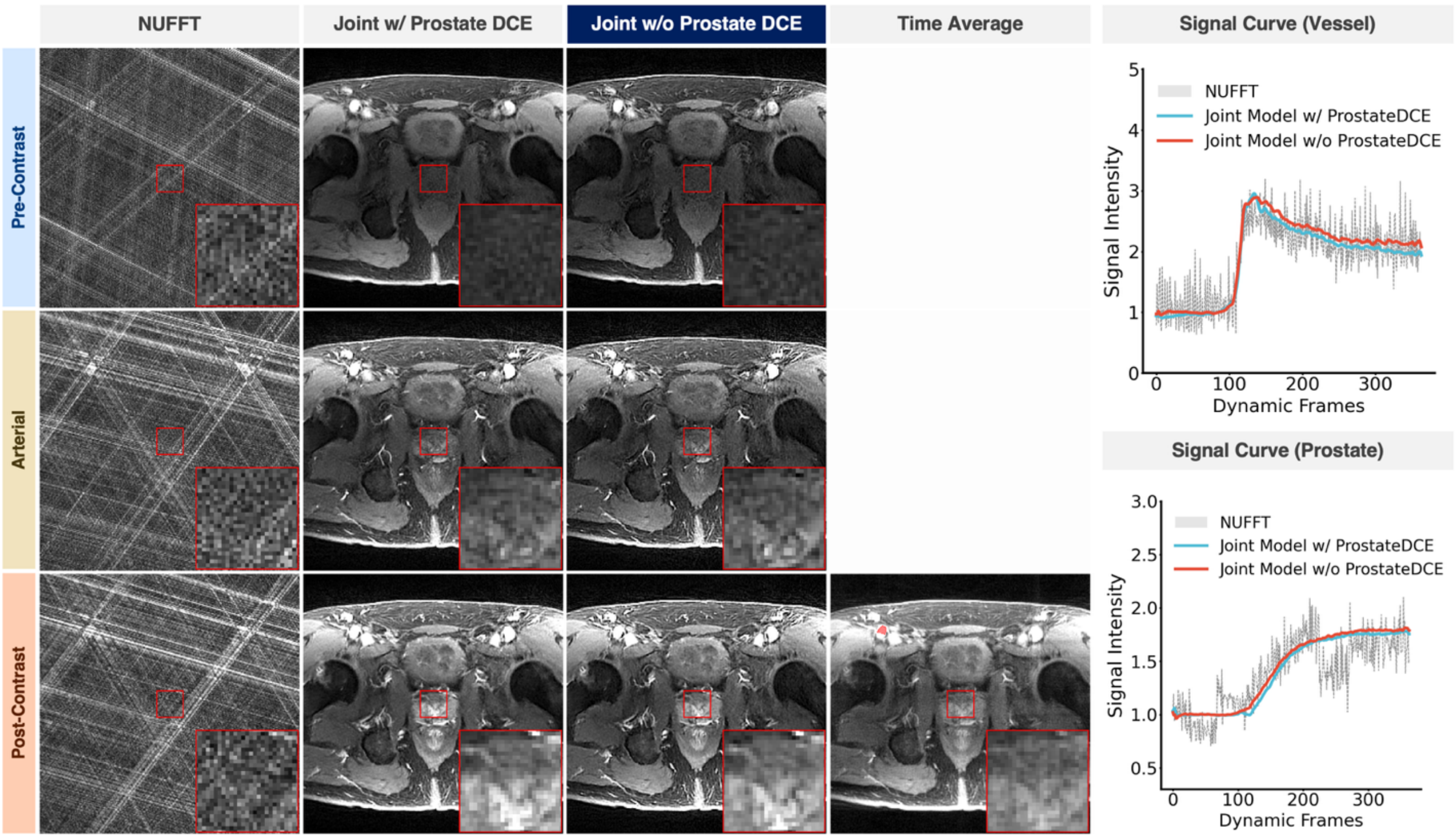

**Figure 8:** Comparison of the original joint DeepGrasp model trained without prostate data and the prostate-inclusive joint model on the same held-out prostate DCE-MRI dataset. Both models achieved comparable image quality and temporal signal changes, demonstrating the ability of the original joint model to generalize to prostate DCE-MRI without including prostate training data.

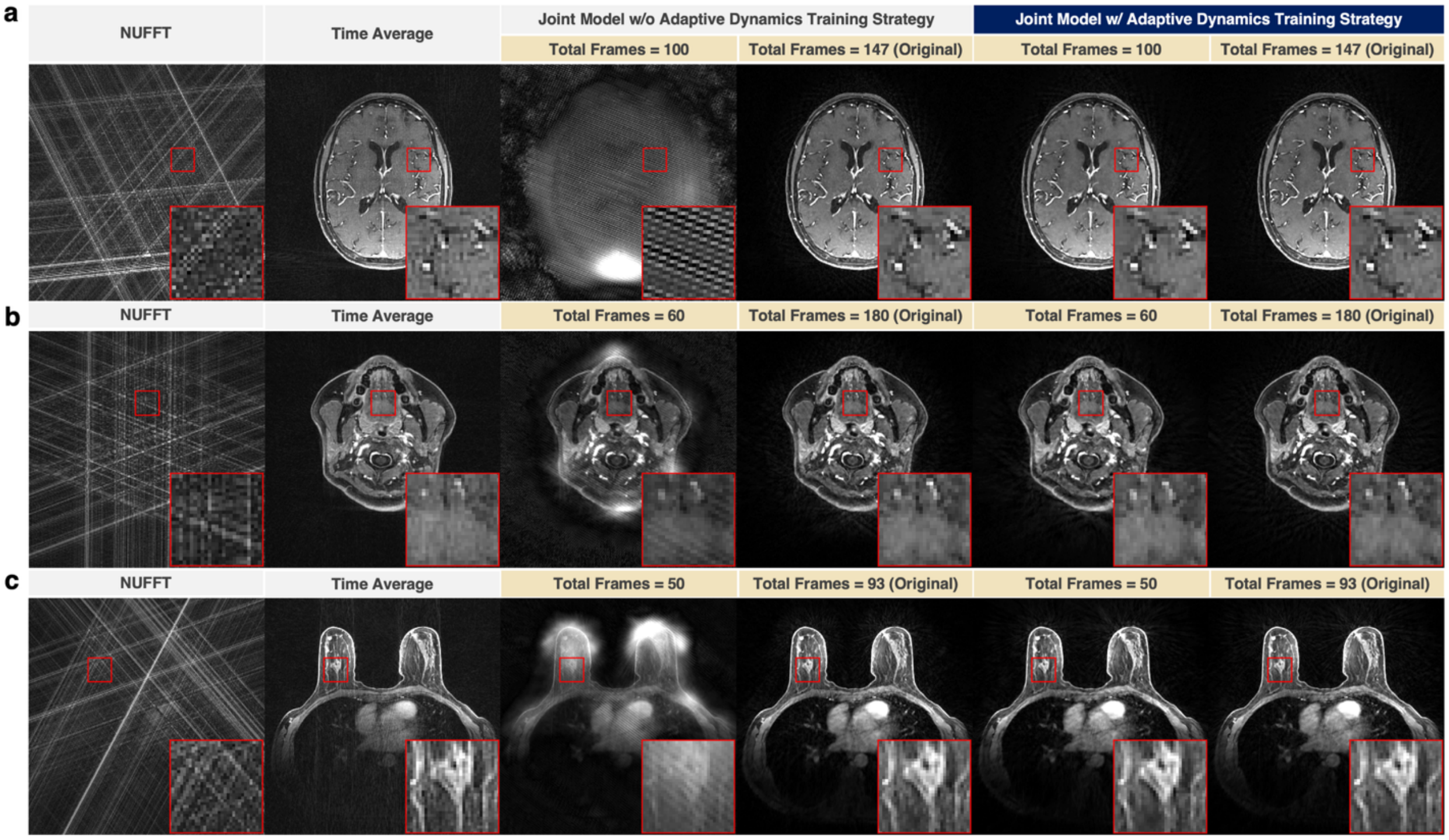

**Figure 9:** Comparison of joint models trained with and without temporal frame-adaptive training for (a) brain, (b) neck, and (c) breast DCE-MRI. Reconstructions using the original and shortened acquisition lengths are shown, and the corresponding numbers of temporal frames are included. The model without frame-adaptive training showed substantial degradation in image quality for shortened acquisitions, while the frame-adaptive model was less affected by the change of acquisition durations.

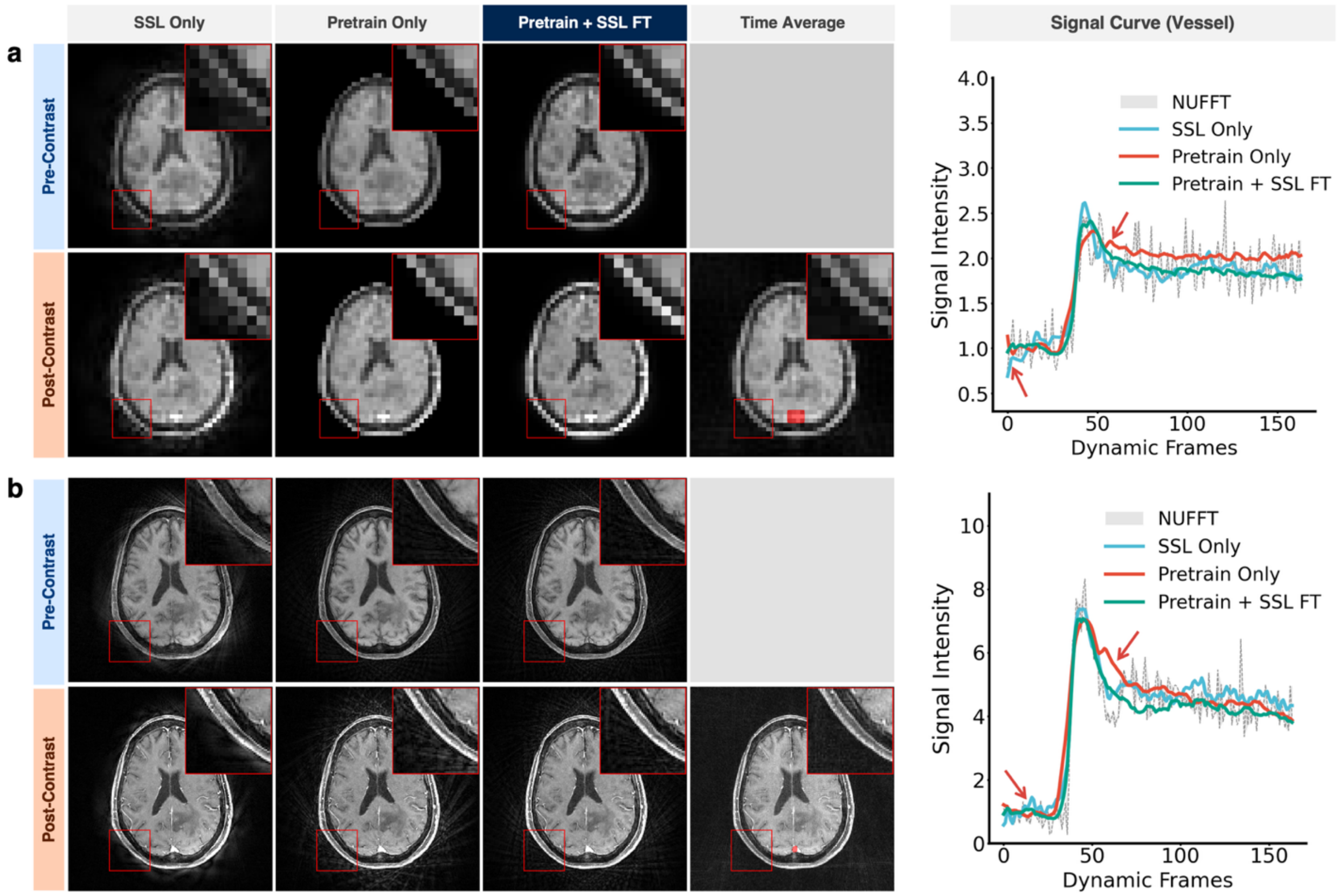

**Figure 10:** Comparison of three temporal basis estimation strategies for brain DCE-MRI. (a) Low-resolution images reconstructed by the low-resolution network. (b) Corresponding high-resolution images reconstructed by the subspace network using the estimated temporal bases. The combination of Pretrain and SSL FT achieved the best performance compared to either strategy alone. Reconstruction errors in the low-resolution images affected temporal basis estimation and propagated to the corresponding high-resolution reconstructions.

# References

1. Feng L, Grimm R, Block KT, et al. Golden-angle radial sparse parallel MRI: combination of compressed sensing, parallel imaging, and golden-angle radial sampling for fast and flexible dynamic volumetric MRI. *Magn Reson Med*. 2014;72(3):707-717. doi:10.1002/mrm.24980

2. Chandarana H, Feng L, Block TK, et al. Free-breathing contrast-enhanced multiphase MRI of the liver using a combination of compressed sensing, parallel imaging, and golden-angle radial sampling. *Invest Radiol*. 2013;48(1):10-16. doi:10.1097/RLI.0b013e318271869c

3. Feng L, Benkert T, Block KT, Sodickson DK, Otazo R, Chandarana H. Compressed sensing for body MRI. *Journal of Magnetic Resonance Imaging*. 2017;45(4):966-987. doi:10.1002/jmri.25547

4. Winkelmann S, Schaeffter T, Koehler T, Eggers H, Doessel O. An optimal radial profile order based on the golden ratio for time-resolved MRI. *IEEE Trans Med Imaging*. 2007;26(1):68-76. doi:10.1109/TMI.2006.885337

5. Feng L. Golden-Angle Radial MRI: Basics, Advances, and Applications. *Journal of Magnetic Resonance Imaging*. April 2022. doi:10.1002/JMRI.28187

6. Feng L, Axel L, Chandarana H, Block KT, Sodickson DK, Otazo R. XD-GRASP: Golden-angle radial MRI with reconstruction of extra motion-state dimensions using compressed sensing. *Magn Reson Med*. 2016;75(2):775-788. doi:10.1002/mrm.25665

7. Chandarana H, Feng L, Ream J, et al. Respiratory motion-resolved compressed sensing reconstruction of free-breathing radial acquisition for dynamic liver magnetic resonance imaging. *Invest Radiol*. 2015;50(11):749-756. doi:10.1097/RLI.0000000000000179

8. Feng L, Wen Q, Huang C, Tong A, Liu F, Chandarana H. GRASP-Pro: imProving GRASP DCE-MRI through self-calibrating subspace-modeling and contrast phase automation. *Magn Reson Med*. 2020;83(1):94-108. doi:10.1002/mrm.27903

9. Feng L, Chandarana H. Accelerated Abdominal MRI: A Review of Current Methods and Applications. *Journal of Magnetic Resonance Imaging*. 2025;62(3):654-672. doi:10.1002/JMRI.29750

10. Feng L. 4D GRASP MRI at Sub-Second Temporal Resolution. *NMR Biomed*. October 2022:e4844. doi:10.1002/NBM.4844

11. Feng L. Live-view 4D GRASP MRI: A framework for robust real-time respiratory motion tracking with a sub-second imaging latency. *Magn Reson Med*. 2023;90(3). doi:10.1002/MRM.29700

12. Xia D, Saju S, Block KT, Feng L. Navistar: Golden-Angle Stack-of-Stars Sampling with Embedded 2D Navigators for Highly-Accelerated 4D Dynamic MRI. In: *Proceedings of the 2023 Annual Meeting of ISMRM, 4794*.

13. Chen J, Huang C, Shanbhogue K, et al. DCE-MRI of the liver with sub-second temporal resolution using GRASP-Pro with navi-stack-of-stars sampling. *NMR Biomed*. September 2024. doi:10.1002/NBM.5262

14. Zhu B, Liu JZ, Cauley SF, Rosen BR, Rosen MS. Image reconstruction by domain-transform manifold learning. *Nature 2018;555(7697):487-492*. 2018;(7697). doi:10.1038/nature25988

15. Hammernik K, Klatzer T, Kobler E, et al. Learning a variational network for reconstruction of accelerated MRI data. *Magn Reson Med*. 2018;79(6):3055-3071. doi:10.1002/mrm.26977

16. Kiryu S, Akai H, Yasaka K, et al. Clinical Impact of Deep Learning Reconstruction in MRI. *Radiographics 2023;43(6):e220133 doi:101148/rg220133*. 2023;(6).

17. Jafari R, Do RKG, LaGratta MD, et al. GRASPNET: Fast spatiotemporal deep learning reconstruction of golden-angle radial data for free-breathing dynamic contrast-enhanced magnetic resonance imaging. *NMR Biomed*. 2023;36(3). doi:10.1002/NBM.4861

18. Murray V, Siddiq S, Crane C, et al. Movienet: Deep space-time-coil reconstruction network without k-space data consistency for fast motion-resolved 4D MRI. *Magn Reson Med*. 2024;91(2):600-614. doi:10.1002/MRM.29892

19. Schlemper J, Caballero J, Hajnal J V., Price AN, Rueckert D. A Deep Cascade of Convolutional Neural Networks for Dynamic MR Image Reconstruction. *IEEE Trans Med Imaging*. 2018;37(2):491-503. doi:10.1109/TMI.2017.2760978

20. Qin C, Schlemper J, Caballero J, Price AN, Hajnal J V., Rueckert D. Convolutional Recurrent Neural Networks for Dynamic MR Image Reconstruction. *IEEE Trans Med Imaging*. 2019;38(1):280-290. doi:10.1109/TMI.2018.2863670

21. Chen Y, Shaw JL, Xie Y, Li D, Christodoulou AG. Deep Learning Within a Priori Temporal Feature Spaces for Large-Scale Dynamic MR Image Reconstruction: Application to 5-D Cardiac MR Multitasking. *Lecture Notes in Artificial Intelligence and Lecture Notes in Bioinformatics*. 2019:495-504.

22. Chen Z, Chen Y, Xie Y, Li D, Christodoulou AG. Data-Consistent Non-Cartesian Deep Subspace Learning for Efficient Dynamic MR Image Reconstruction. *Proceedings - International Symposium on Biomedical Imaging*. 2022;2022-March. doi:10.1109/ISBI52829.2022.9761497

23. Jun Y, Arefeen Y, Cho J, et al. Zero-DeepSub: Zero-shot deep subspace reconstruction for rapid multiparametric quantitative MRI using 3D-QALAS. *Magn Reson Med*. 2024;91(6):2459-2482. doi:10.1002/MRM.30018

24. Zhao R, Peng X, Kelkar VA, Anastasio MA, Lam F. High-Dimensional MR Reconstruction Integrating Subspace and Adaptive Generative Models. *IEEE Trans Biomed Eng*. 2024;71(6):1969-1979. doi:10.1109/TBME.2024.3358223

25. Blumenthal M, Fantinato C, Unterberg-Buchwald C, Haltmeier M, Wang X, Uecker M. Self-supervised learning for improved calibrationless radial MRI with NLINV-Net. *Magn Reson Med*. 2024;92(6):2447-2463. doi:10.1002/MRM.30234

26. Yaman B, Hosseini SAH, Moeller S, Ellermann J, Uğurbil K, Akçakaya M. Self-supervised learning of physics-guided reconstruction neural networks without fully sampled reference data. *Magn Reson Med*. 2020;84(6):3172-3191. doi:10.1002/MRM.28378

27. Knoll F, Hammernik K, Kobler E, Pock T, Recht MP, Sodickson DK. Assessment of the generalization of learned image reconstruction and the potential for transfer learning. *Magn Reson Med*. 2019;81(1):116-128. doi:10.1002/MRM.27355

28. Johnson PM, Muckley MJ, Bruno M, et al. Joint Multi-anatomy Training of a Variational Network for Reconstruction of Accelerated Magnetic Resonance Image Acquisitions. *Lecture Notes in Computer Science (including subseries Lecture Notes in Artificial Intelligence and Lecture Notes in Bioinformatics)*. 2019;11905 LNCS:71-79. doi:10.1007/978-3-030-33843-5_7

29. Fujita N, Yokosawa S, Shirai T, Terada Y. Numerical and Clinical Evaluation of the Robustness of Open-source Networks for Parallel MR Imaging Reconstruction. *Magnetic Resonance in Medical Sciences*. 2024;23(4):460-478. doi:10.2463/MRMS.MP.2023-0031

30. Feng L, Block KT, Chandarana H, Sodickson DK. GRASP MRI: A Decade of Innovation from Bench to Bedside. *arXiv:2605.24815 [physics.med-ph]*. May 2026.

31. Pei H, Chandarana H, Sodickson D, Feng L. DeepGrasp4D: A General Framework for Highly-Accelerated Real-Time 4D Golden-Angle Radial MRI Using Deep Learning . In: *Proc. Intl. Soc. Mag. Reson. Med. 31 (2024). P0040*.

32. Pei H, Feng L. Deep Learning-Optimized GRASP-Pro Reconstruction for Highly-Accelerated DCE-MRI. In: *Proceedings of 2025 ISMRM Annual Meeting, Honolulu, USA. 1136*.

33. Pei H, Chen J, Wang Y, Chandarana H, Feng L. All-in-One DeepGrasp: A Unified Self-Supervised Model for Accelerated 4D Radial MRI Across Organs, Resolutions, and Dynamics. In: *2026 ISMRM Annual Meeting Proceedings, Cape Town, South Africa. 503-03-001*.

34. Benkert T, Tian Y, Huang C, DiBella EVR, Chandarana H, Feng L. Optimization and validation of accelerated golden-angle radial sparse MRI reconstruction with self-calibrating GRAPPA operator gridding. *Magn Reson Med*. 2018;80(1):286-293. doi:10.1002/mrm.27030

35. Seiberlich N, Breuer FA, Blaimer M, Barkauskas K, Jakob PM, Griswold MA. Non-Cartesian data reconstruction using GRAPPA operator gridding (GROG). *Magn Reson Med*. 2007;58(6):1257-1265. doi:10.1002/MRM.21435

36. Seiberlich N, Breuer F, Blaimer M, Jakob P, Griswold M. Self-calibrating GRAPPA operator gridding for radial and spiral trajectories. *Magn Reson Med*. 2008;59(4):930-935. doi:10.1002/MRM.21565

37. Sriram A, Zbontar J, Murrell T, et al. End-to-End Variational Networks for Accelerated MRI Reconstruction. *Lecture Notes in Artificial Intelligence and Lecture Notes in Bioinformatics*. 2020:64-73.

38. Chen J, Pei H, Maier C, et al. Self-Supervised Joint Reconstruction and Denoising of T2-Weighted PROPELLER MRI of the Lung at 0.55T. *Magn Reson Med*. 2025. doi:10.1002/mrm.70224

39. Pei H, Janjušević N, Luo R, et al. Hybrid learning: a combination of self-supervised and supervised learning for joint MRI reconstruction and denoising in low-field MRI. *Phys Med Biol*. 2026;71(12). doi:10.1088/1361-6560/AE792B

40. Chen J, Zhou K, Pei H, et al. Distortion-Free High-Resolution PROPELLER-DWI: Technical Advances and Initial Demonstration for the Prostate. *Magn Reson Med*. 2026. doi:10.1002/MRM.70685

41. Kingma DP, Ba JL. Adam: A Method for Stochastic Optimization. *3rd International Conference on Learning Representations, ICLR 2015 - Conference Track Proceedings*. December 2014. doi:10.48550/arxiv.1412.6980

42. Chen J, Xia D, Huang C, Shanbhogue K, Chandarana H, Feng L. Free-breathing time-resolved 4D MRI with improved T1-weighting contrast. *NMR Biomed*. 2024;37(12):e5247. doi:10.1002/nbm.5247

43. Kim SG, Feng L, Grimm R, et al. Influence of temporal regularization and radial undersampling factor on compressed sensing reconstruction in dynamic contrast enhanced MRI of the breast. *Journal of Magnetic Resonance Imaging*. 2016;43(1):261-269. doi:10.1002/JMRI.24961

44. Zhang J, Feng L, Otazo R, Kim SG. Rapid dynamic contrast-enhanced MRI for small animals at 7T using 3D ultra-short echo time and golden-angle radial sparse parallel MRI. *Magn Reson Med*. 2019;81(1):140-152. doi:10.1002/mrm.27357

45. Kim SG, Bae J, Moy L, Heacock L, Feng L, Solomon E. Dynamic breast MRI with Flexible Temporal Resolution Aided by Deep Learning. *Nature Communications 2026*. May 2026. doi:10.1038/S41467-026-72776-Z

46. Bae J, Huang Z, Knoll F, et al. Estimation of the capillary level input function for dynamic contrast-enhanced MRI of the breast using a deep learning approach. *Magn Reson Med*. 2022;87(5):2536-2550. doi:10.1002/MRM.29148

47. Sourbron S. Technical aspects of MR perfusion. *Eur J Radiol*. 2010;76(3):304-313. doi:10.1016/J.EJRAD.2010.02.017

48. Cha S. Perfusion MR imaging: Basic principles and clinical applications. *Magn Reson Imaging Clin N Am*. 2003;11(3):403-413. doi:10.1016/S1064-9689(03)00066-7

49. Essig M, Shiroishi MS, Nguyen TB, et al. Perfusion MRI: The Five Most Frequently Asked Technical Questions. *AJR Am J Roentgenol 2013;200(1):24-34 doi:102214/AJR129543*. 2013;(1). doi:10.2214/AJR.12.9543

# Supporting Information Figures

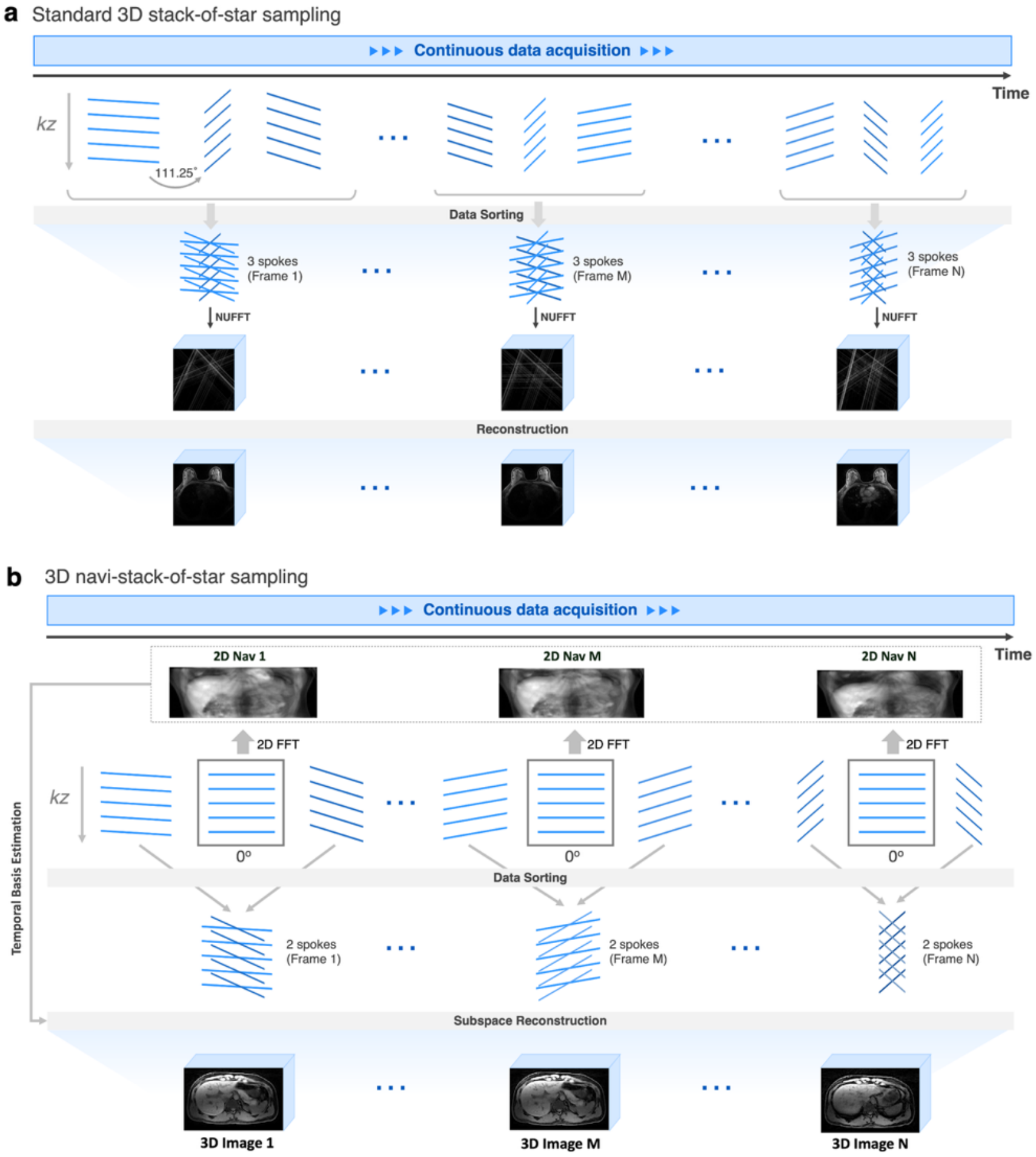

**Figure S1:** (a) Overview of standard 3D stack-of-stars sampling (Type-1 k-space). For Type-1 acquisitions, continuously acquired multi-coil radial data were sorted into dynamic frames, each containing three consecutive imaging spokes. (b) Overview of navigator-enabled 3D stack-of-stars sampling (Type-2 k-space). For Type-2 navi-stack-of-stars acquisitions, a 2D navigator in the $k_x$-$k_z$ plane was acquired at a fixed rotation angle of 0° after every two golden-angle imaging spokes. The navigators used the same acquisition parameters as the imaging spokes to preserve the steady state. A 2D FFT was applied to the navigator data to obtain 2D projection images that captured temporal changes associated with respiratory motion and contrast enhancement. These projections were used to estimate the temporal basis and were not used for image reconstruction. Each frame contained only two imaging spokes acquired immediately before each navigator.

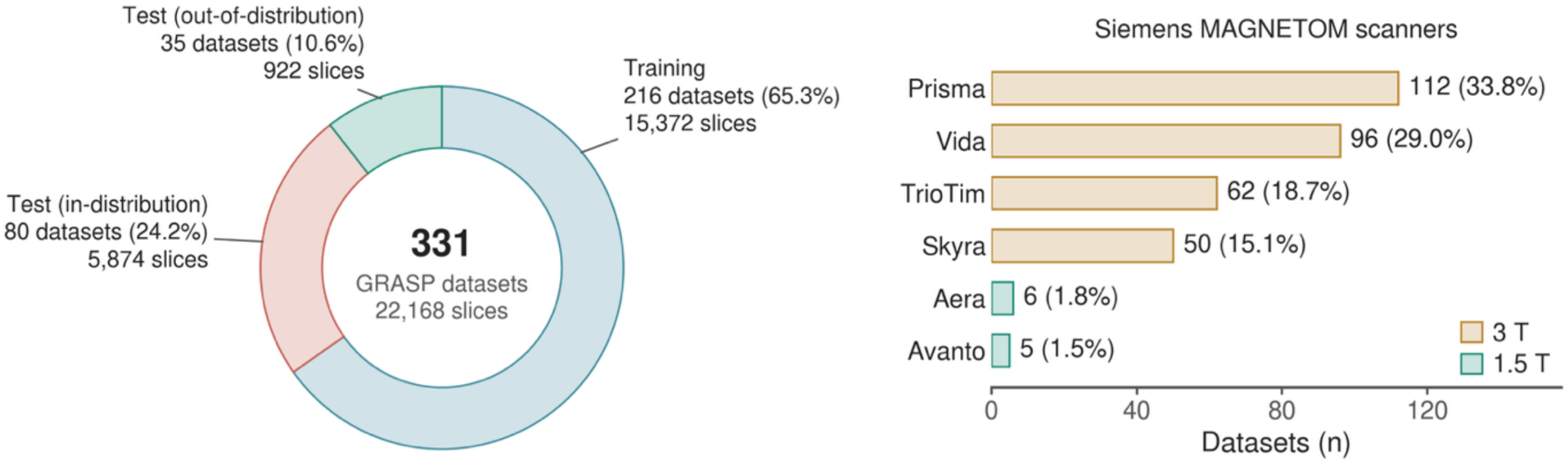

| | | Organs | Num of Subjects<br>( Train \| Test ) | Num of Slices<br>( Train \| Test ) | Num of Frames<br>( Train \| Test ) | Matrix Size | FOV | Slice Thickness (mm) | TR/TE (ms) |
|---|---|---|---|---|---|---|---|---|---|
| **In-Distribution Data** | ○ | Brain DCE | 51 \| 20 | 4,944 \| 1,939 | 147 \| 131, 147, 184, 196, 197 | 256 × 256 | 256 × 256 | 1.7–2.5 | 3.60–6.86 / 1.68–2.10 |
| | ○ | Neck DCE | 35 \| 15 | 3,384 \| 1,532 | 180 \| 180, 197 | 256 × 256 | 256 × 256 | 2.6–3.0 | 3.65 / 1.73 |
| | ○ | Breast DCE | 47 \| 15 | 3,908 \| 1,259 | 93 \| 93 | 320 × 320 | 320 × 320 | 2.5, 2.8 | 4.87 / 1.80 |
| | ◇ | Liver DCE | 27 \| 10 | 1,080 \| 400 | 500 \| 500 | 256 × 256 | 360 × 360 | 5.0, 6.0 | 3.12–4.09 / 1.46 |
| | ◇ | Non-Contrast Liver | 56 \| 20 | 2,056 \| 744 | 497 \| 497 | 256 × 256 | 360 × 360 | 5.0, 6.0 | 2.51–3.20 / 1.16–1.46 |
| **Out-Of-Distribution Data** | ○ | Prostate DCE | 0 \| 30 | 0 \| 684 | - \| 364 | 256 × 256 | 240 × 240 | 3.0 | 4.12 / 1.96 |
| | ○ | Lung DCE | 0 \| 1 | 0 \| 38 | - \| 364 | 256 × 256 | 350 × 350 | 5.0 | 3.50 / 1.55 |
| | ○ | Pediatric DCE | 0 \| 4 | 0 \| 200 | - \| 264 | 256 × 256 | 250 × 250 | 4.0 | 4.24 / 2.07 |

○ k-space Type 1 (Standard 3D Stack-of-Star Sampling) ◇ k-space Type 2 (3D Navi-Stack-of-Star Sampling) **Train & Validation** **Test**

**Figure S2:** Summary of the dataset distribution and detailed acquisition parameters. The upper panels show the distribution of 331 clinical MRI raw datasets (22,168 image slices) across training/validation and test sets and across six MRI scanner models. The bottom panel summarizes the numbers of subjects, slices, and temporal frames, along with detailed acquisition parameters for eight applications. Blue and red in the bottom panel indicate training/validation and test datasets, respectively. Circles and diamonds represent Type-1 and Type-2 k-space data, respectively.

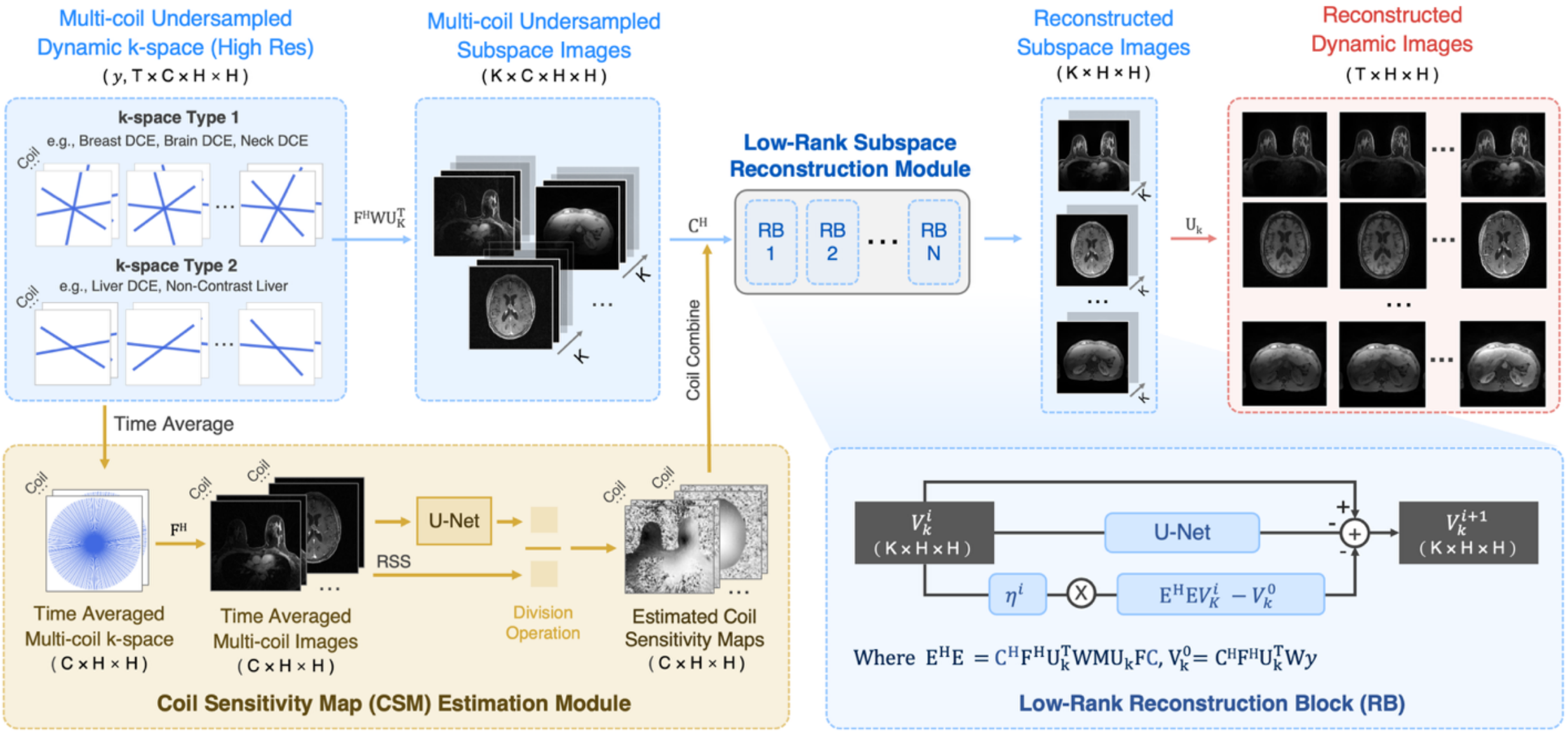

**Figure S3:** Architecture of the subspace network for high-resolution dynamic image reconstruction. The subspace network consists of a coil sensitivity map (CSM) estimation module and a low-rank subspace reconstruction module. The CSM estimation module uses a U-Net to estimate coil sensitivity maps from time-averaged multi-coil images. The estimated temporal basis is used to compress the multi-coil undersampled dynamic k-space data into a low-dimensional subspace with K components. The reconstruction module performs iterative reconstruction directly in the subspace through multiple unrolled reconstruction blocks (RBs), each combining a physics-guided data-consistency operation with a spatial U-Net. The reconstructed high-resolution subspace images are then transformed into high-resolution dynamic images using the estimated temporal basis.

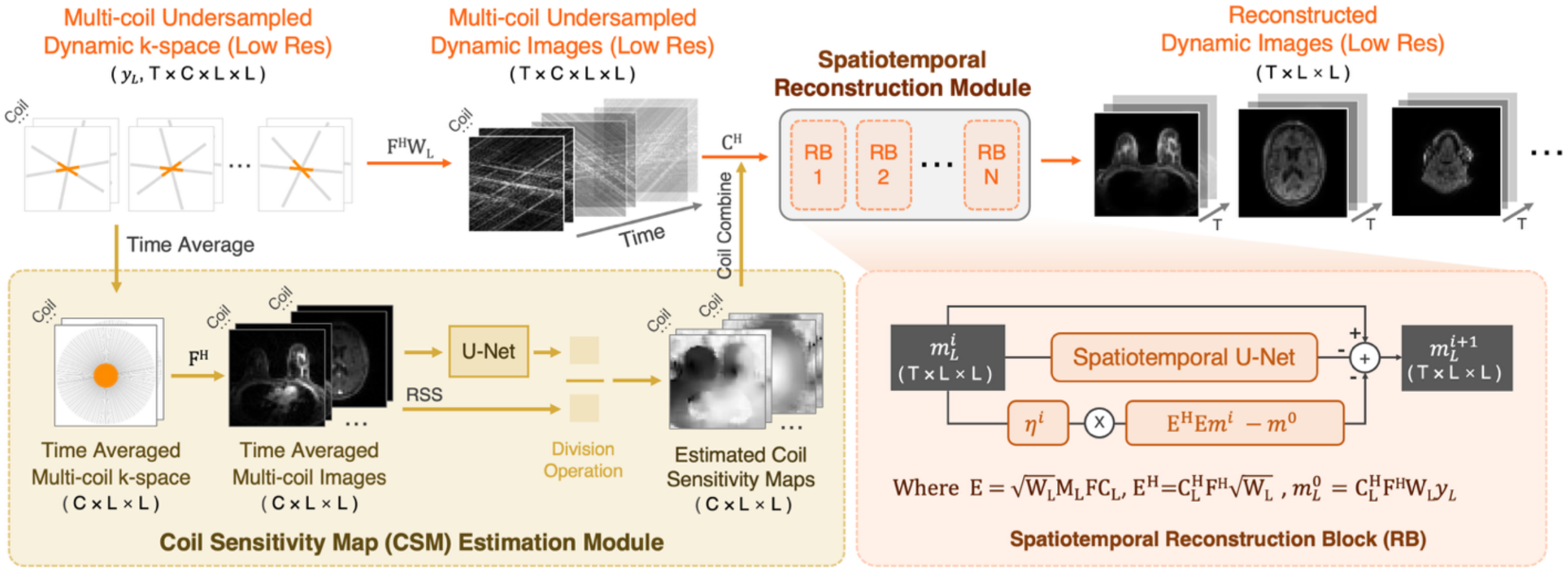

**Figure S4:** Architecture of the low-resolution network. The low-resolution network consists of a coil sensitivity map (CSM) estimation module and a spatiotemporal reconstruction module. The CSM estimation module uses a 2D U-Net to estimate coil sensitivity maps from time-averaged multi-coil images. The reconstruction module takes the initial coil-combined low-resolution dynamic images as input and performs iterative reconstruction through multiple unrolled reconstruction blocks (RBs), each combining a physics-guided data-consistency operation with a spatiotemporal U-Net.

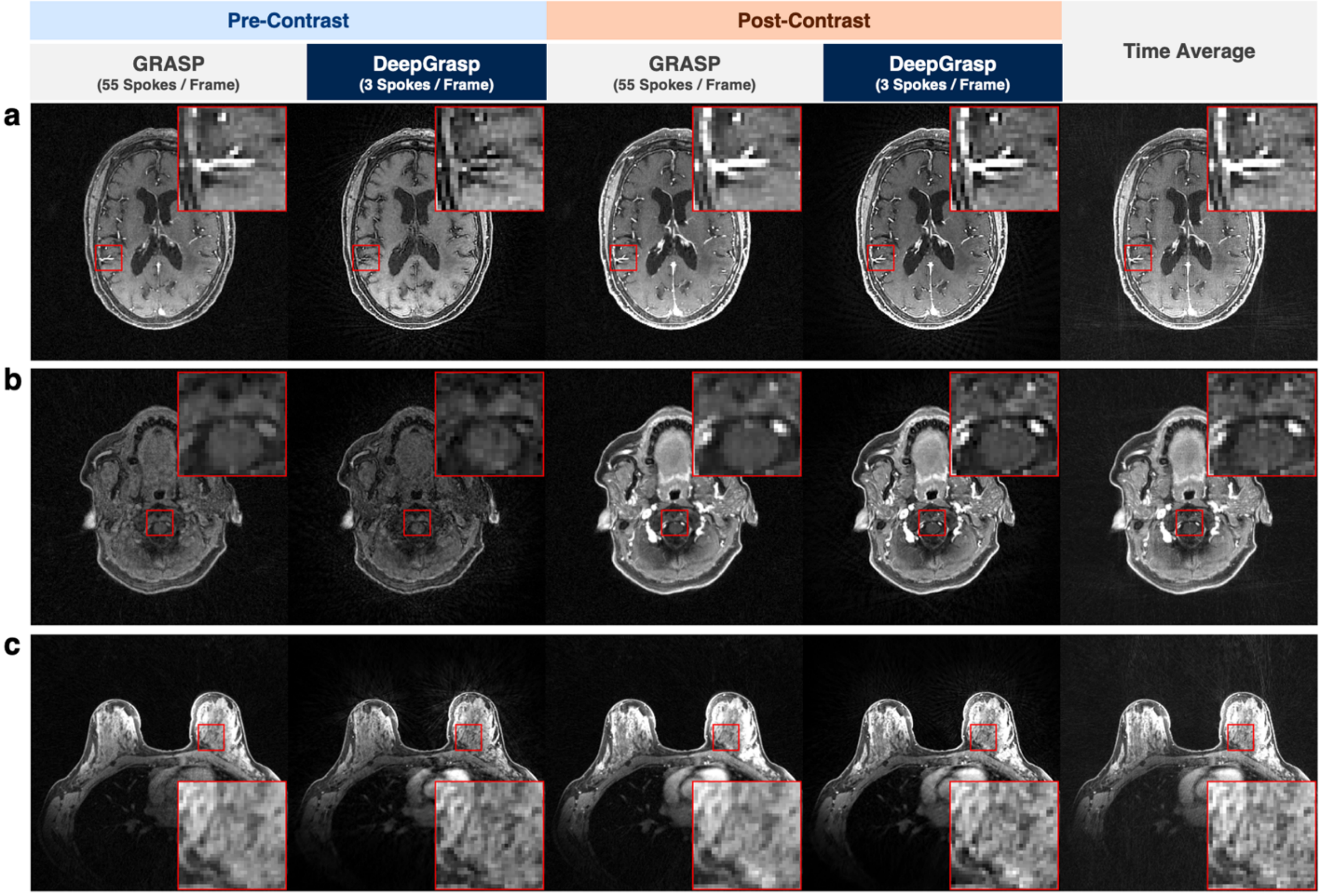

**Figure S5:** Comparison of standard GRASP with 55 spokes per frame and DeepGrasp with 3 spokes per frame for brain, neck, and breast DCE-MRI in pre-contrast and post-contrast phases. DeepGrasp yielded comparable or sharper anatomical details despite the substantially higher temporal resolution.

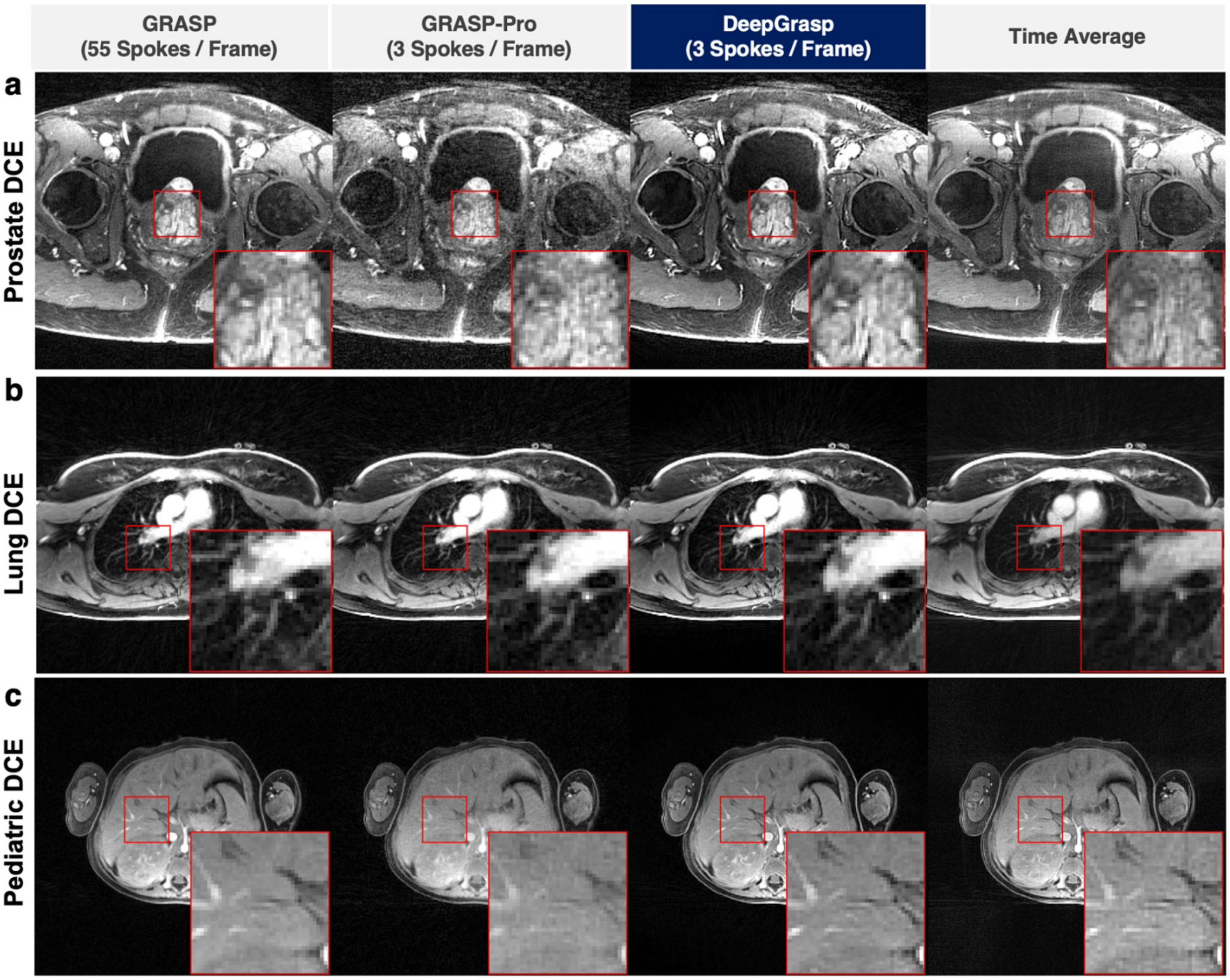

**Figure S6:** Comparison of standard GRASP, GRASP-Pro, and DeepGrasp for three evaluation applications not included during training. DeepGrasp reduced undersampling artifacts compared to GRASP-Pro and yielded clearer anatomical details without application-specific training.

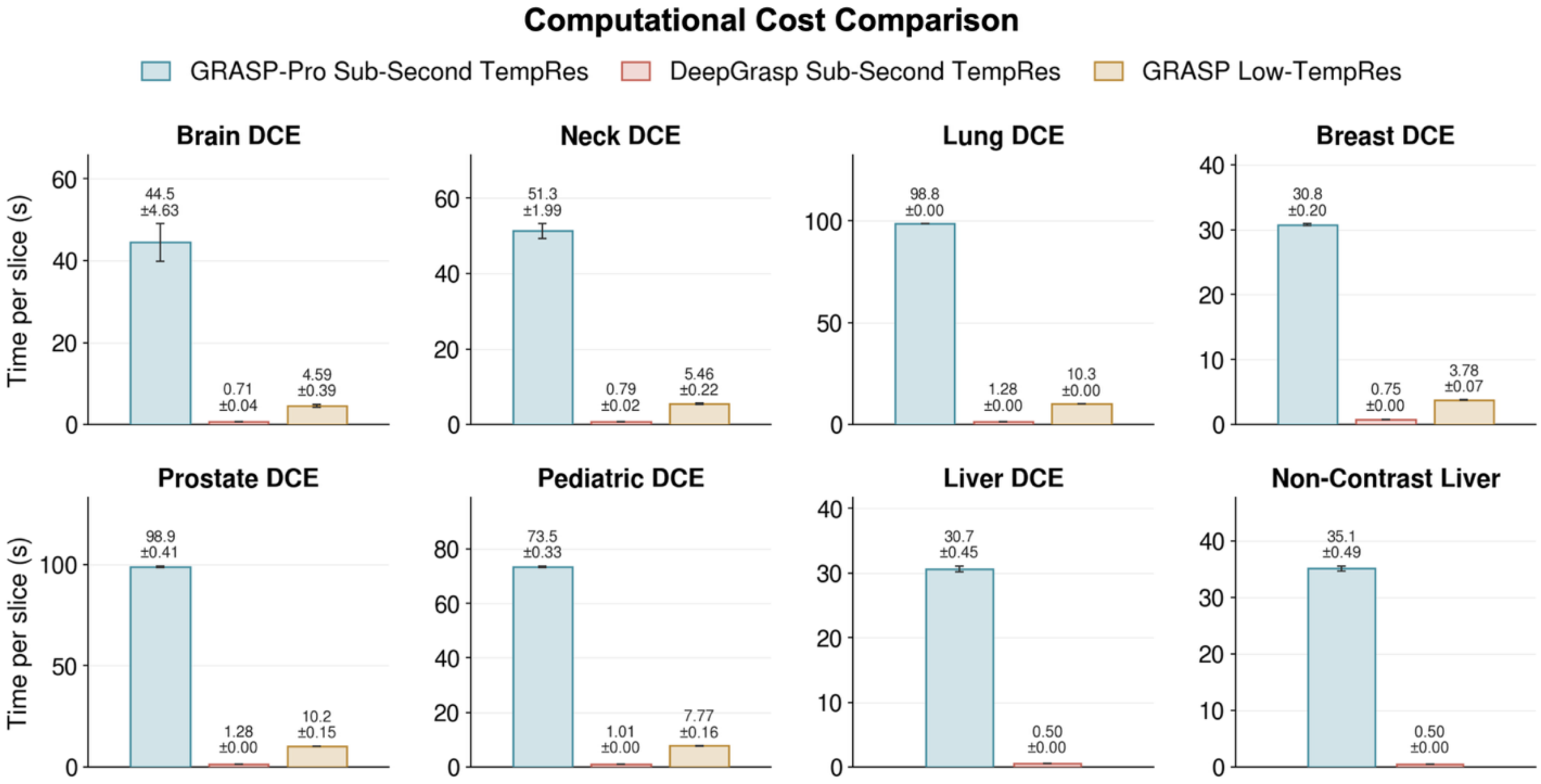

**Figure S7:** Mean reconstruction time per slice for DeepGrasp, GRASP-Pro, and GRASP. DeepGrasp achieved substantially reduced reconstruction time compared to both GRASP-Pro and standard GRASP.

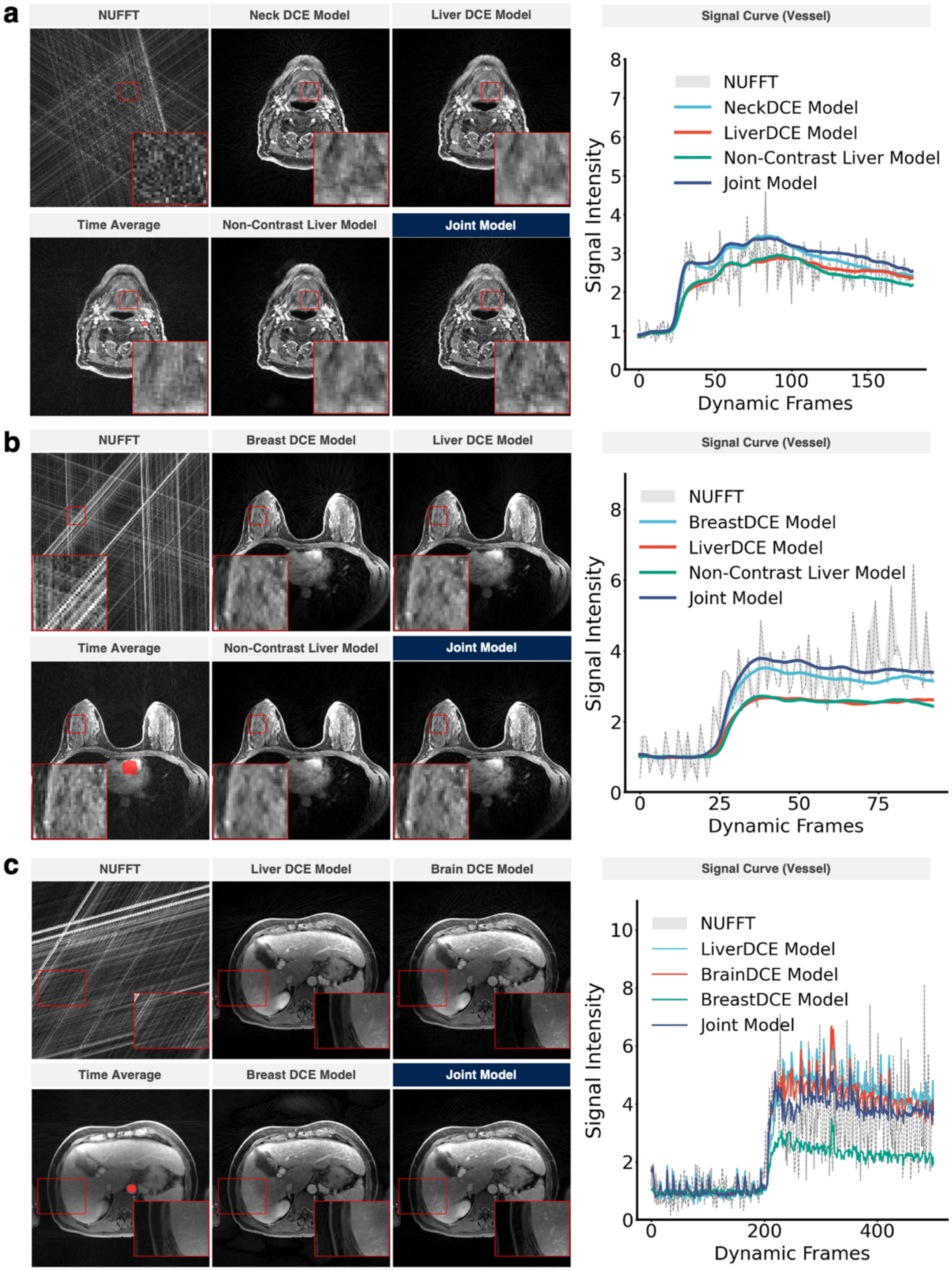

**Figure S8:** Comparison of the joint model and different application-specific models for neck, breast, and liver DCE-MRI. The joint model achieved performance comparable to the corresponding matched application-specific models, while models trained on other applications showed reduced image quality and less accurate temporal signal curves.

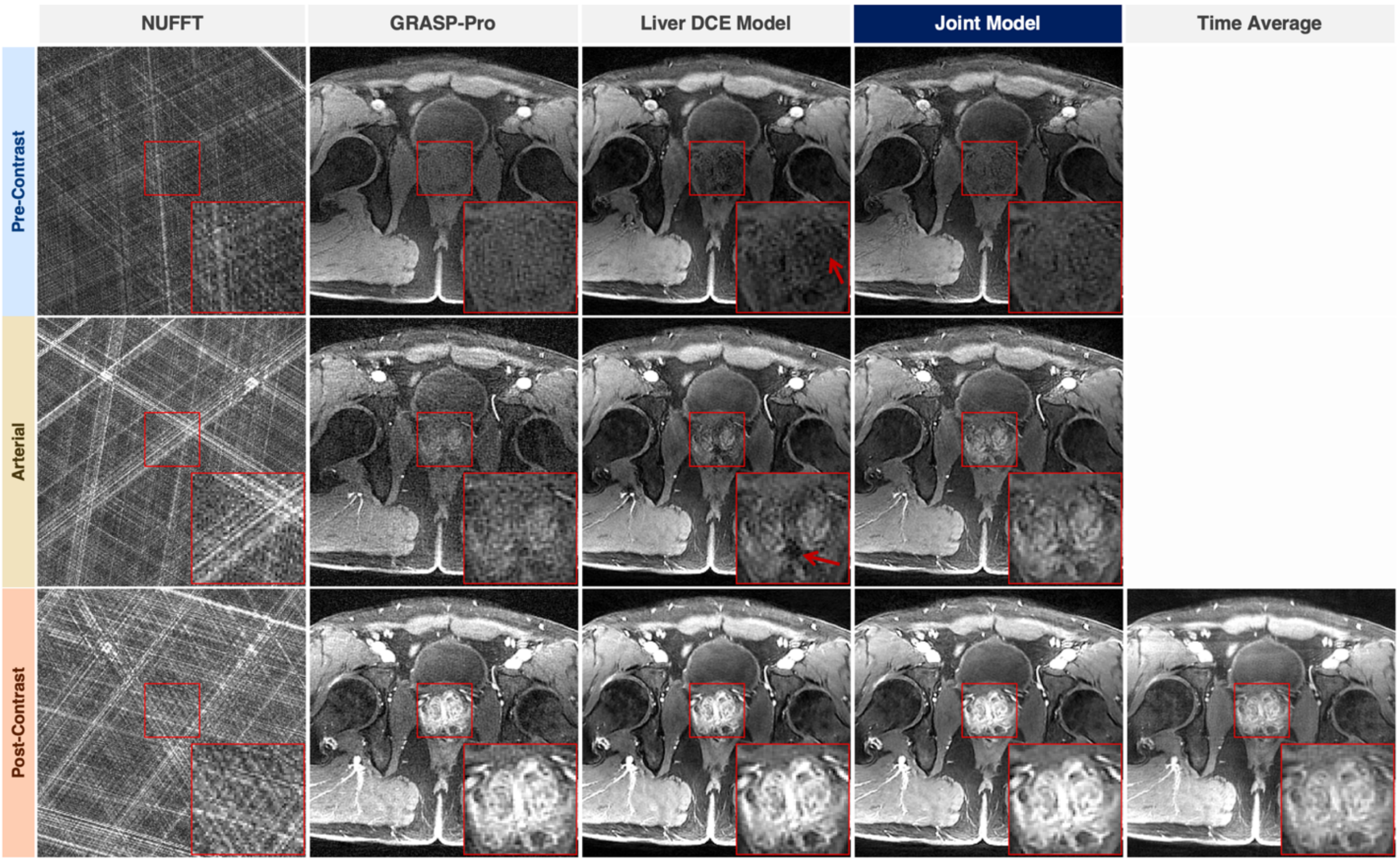

**Figure S9:** Comparison of GRASP-Pro, the liver DCE-MRI-specific model, and the joint DeepGrasp model for prostate DCE-MRI. Using the liver-specific model for prostate reconstruction generated noticeable artifacts, particularly in the pre-contrast and arterial phases, while the joint model yielded cleaner images with more consistent anatomical details.

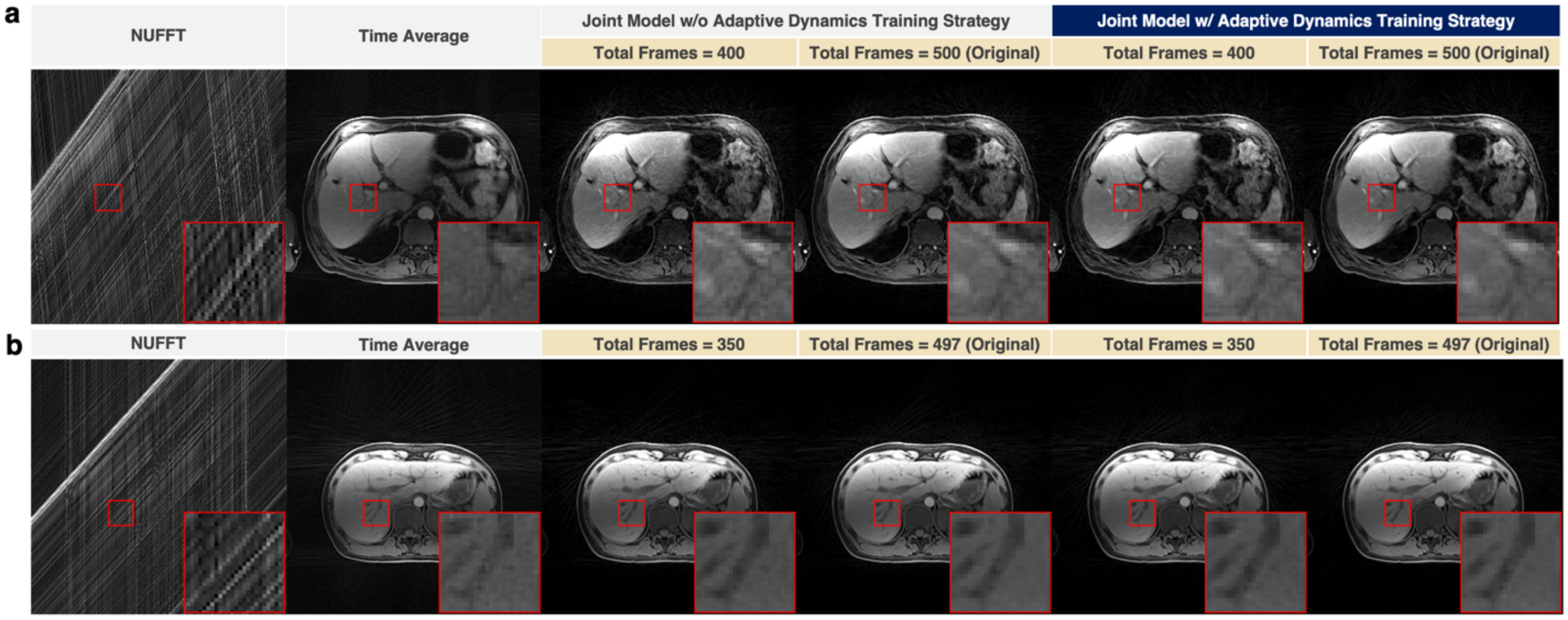

**Figure S10:** Comparison of models trained with and without temporal frame-adaptive training for (a) liver DCE-MRI and (b) non-contrast liver 4D MRI. Reconstructions using the original and shortened acquisition lengths are shown. Differences in image quality between the two training strategies were observed for shortened liver MRI acquisitions, although they were less pronounced than those observed in Type-1 applications in Figure 9.

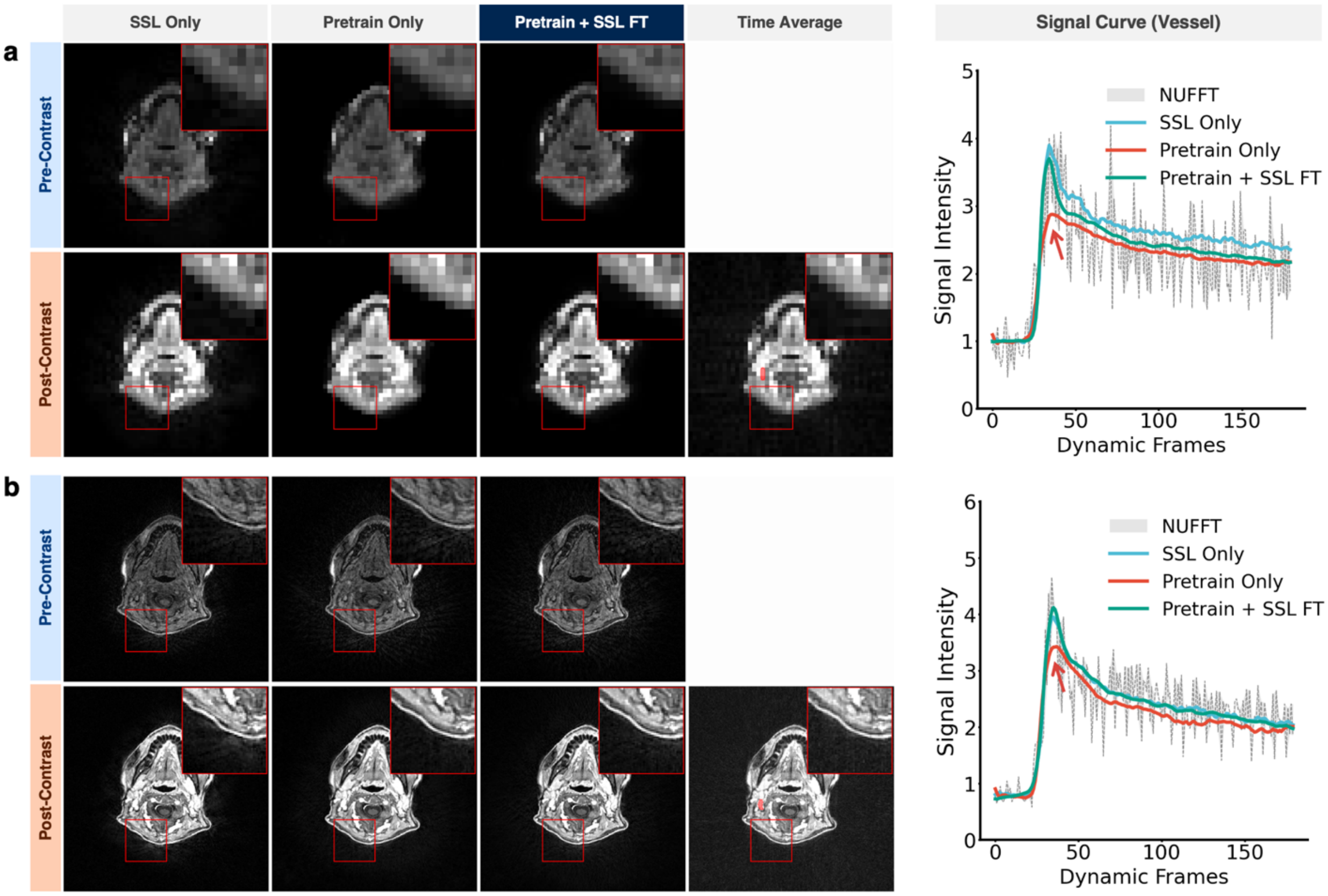

**Figure S11:** Comparison of self-supervised training (SSL) alone, supervised pre-training (Pretrain) alone, and the combination of both (Pretrain + SSL FT) for neck DCE-MRI. The combined training strategy reduced reconstruction artifacts in both low-spatial-resolution and full-resolution images and yielded more consistent temporal signal curves.

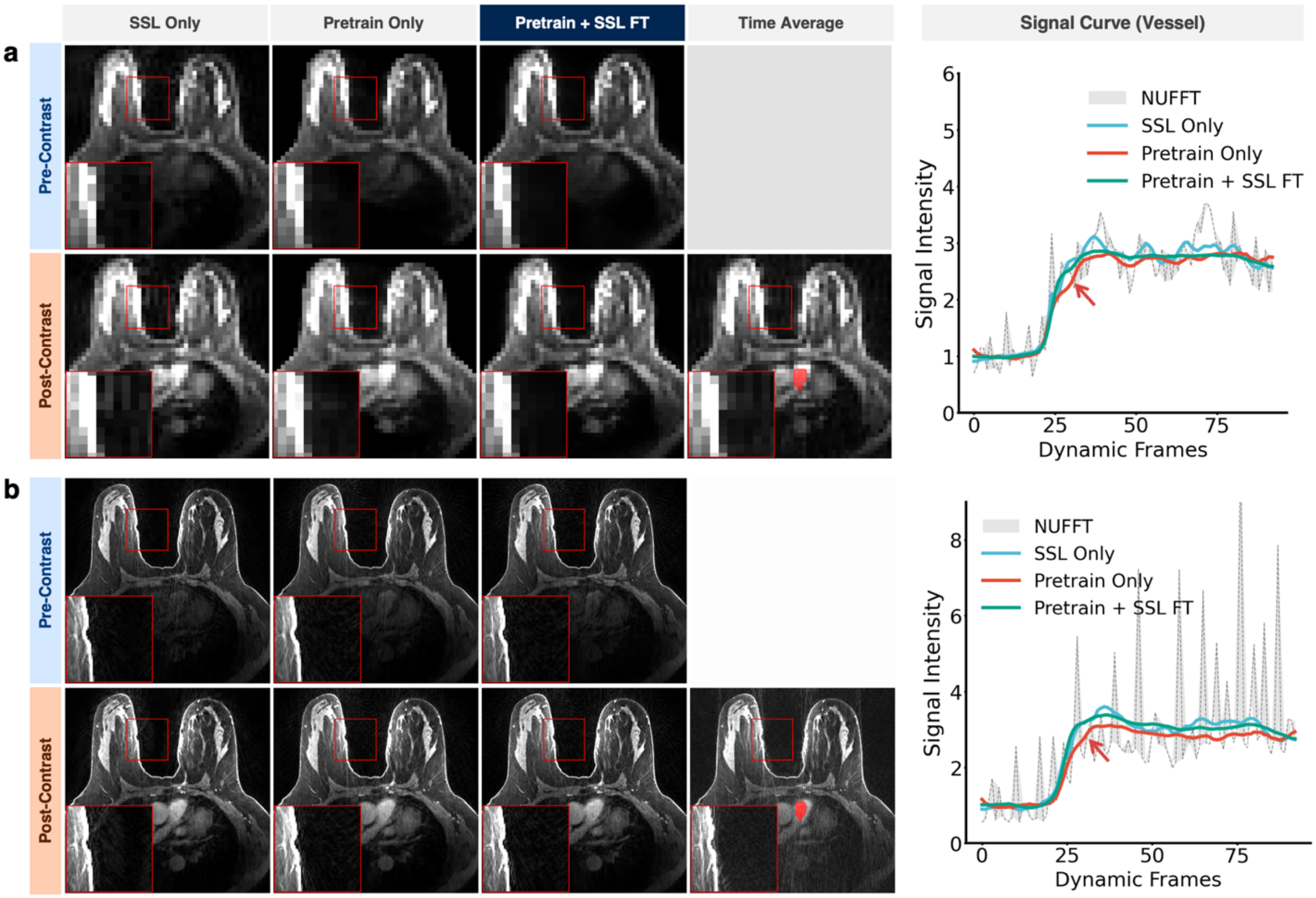

**Figure S12:** The same comparison as shown in Figure S11 for breast DCE-MRI. The combined training strategy improved anatomical details and reduced artifacts in both the low-spatial-resolution and full-resolution images.